\documentclass[prb,twocolumn,nofootinbib]{revtex4-2}

\usepackage{pifont} 

\usepackage[utf8]{inputenc}
\usepackage[a4paper]{geometry}
\usepackage{hyperref}
\usepackage{graphicx}
\usepackage[dvipsnames]{xcolor}
\usepackage{multirow}
\usepackage[normalem]{ulem}

\usepackage{setspace}
\usepackage[caption=false]{subfig}
\usepackage[T1]{fontenc}

\usepackage{amsmath}
\usepackage{amssymb}
\usepackage{amsfonts, relsize, color}
\usepackage{mathrsfs}
\usepackage{mathtools}
\usepackage{physics}
\usepackage{bbm}
\usepackage{bbold}
\usepackage{cancel}
\usepackage{MnSymbol}

\begin{document} 

\title{Interplay between contact and dipolar interactions in a homogeneous three-dimensional Bose gas}

\author{Konstantinos Ladovrechis$^1$ and Flavio S. Nogueira$^2$}
\affiliation{$^1$Theoretische Physik III, Ruhr-Universität Bochum, D-44801 Bochum, Germany,}
\affiliation{$^2$Institute for Theoretical Solid State Physics, IFW Dresden, Helmholtzstr. 20, 01069 Dresden, Germany}

\begin{abstract}
In the present work, we investigate the interplay between purely short-range and dipole-dipole interactions in a homogeneous three-dimensional Bose gas at zero and finite temperatures. In the former regime, the exact renormalization-group equation for the coupling constant of purely short-range interactions is found to be invariant against dipole-dipole interactions to all orders of quantum corrections. At finite temperatures, we employ the large-$N$ method to derive an analytical estimation for the shift of the critical temperature. Remarkably, dipole-dipole interactions have a vanishing contribution, thus one recovers the corresponding well-known result for a homogeneous three-dimensional Bose gas with the purely short-range interactions. Subsequently, we study the spectrum around zero momentum in the large-$N$ limit and identify the necessary conditions for the emergence of a temperature-independent non-interacting spectrum as well as an anisotropic phonon-like spectrum in the weakly interacting regime.

\end{abstract}

\date{\today}

\maketitle

\section{Introduction}
Understanding the intricacies of ultracold quantum gases has fascinated the physics community since the experimental realization of the Bose-Einstein condensate \cite{Anderson1995,Davis1995,Bradley1997} and its fermionic variant \cite{DeMarco1999,Schrek2001,Truscott2001}. Despite being regarded as dilute systems compared to liquids and solids, ultracold quantum gases depend significantly on the strength of interparticle interactions as far as their measurable properties are concerned \cite{Lahaye2009,Chomaz2022}. The simplest form of such an interaction is a two-body, isotropic and short-range interaction simulating the \textit{s-wave} scattering process taking place among the constituent particles. A possible extension of that interaction is the addition of a dipole potential which inherently possesses spatial anisotropy and a long-range part. In particular for Bose gases, the confluence of \textit{purely} short-range and dipole-dipole interactions has given rise to a striking phenomenology, such as the generation of quantized vortex structures and the emergence of dipolar superfluidity \cite{Ticknor2011,Tanzi2021}, the existence of \textit{rotons} \cite{Ronen2007,Chomaz2018}, as well as the associated formation of stable and self-bound quantum droplets \cite{Ferrier2016,Bisset2021} and supersolids \cite{Tanzi2019,Bottcher2019,Chomaz2019}.
\par In the present work, we further investigate the interplay between purely short-range and dipole-dipole interactions in a physical system modeled by a \textit{homogeneous} and dilute Bose gas in three spatial dimensions. To that end, we first introduce in Sec.~\ref{sec:Model} the corresponding action and in Sec.~\ref{sec:ZeroTemperature} we study the zero-temperature behavior of the involved coupling constants in the strongly interacting regime under the Wilsonian renormalization-group scheme \cite{Herbut2007,Goldenfeld2018}. By deriving \textit{closed} expressions for the renormalization of those coupling constants, we conclude that the exact renormalization-group equation derived by Uzunov \cite{Uzunov1981} for the coupling constant of purely short-range interactions is robust against dipole-dipole interactions to all orders of quantum corrections. In Sec.~\ref{sec:LargeNAnalysis} we turn our focus on the finite-temperature regime, where a low-energy field theory is constructed for particle and hole states in the vicinity of zero momentum with purely short-range and dipole-dipole interactions treated within the large-$N$ scheme \cite{ZinnJustin2002}. Utilizing such an effective model, we derive in Sec.~\ref{sec:ShiftCriticalTemperature} an analytical estimation for the shift of the critical temperature of the bosonic dipolar gas in terms of the \textit{s-wave} scattering strength. Noteworthy, the contribution from dipole-dipole interactions is zero to order $\mathcal{O}(1/N^2)$, thus the resulting estimation reproduces the one derived for a classical gas with purely short-range interactions. In Sec.~\ref{sec:Spectrum}, we provide analytical estimations regarding the interacting spectrum in the large-$N$ limit at zero and finite temperatures. Conditions for the emergence of an anisotropic phonon-like spectrum and, surprisingly, of a robust temperature-independent non-interacting spectrum are formulated with respect to the orientation of the dipole moments in the weakly interacting regime. Finally, in Sec.~\ref{sec:Conclusions}, we conclude the present work by summarizing the results derived in the aforementioned sections.
\section{Model}\label{sec:Model}
A homogeneous Bose gas in three spatial dimensions with purely short-range and dipole-dipole interactions is described by the action \cite{Lahaye2009,Chomaz2022}
\begin{flalign}\label{eq:ActionForBosonicDipolarGas}
	&S=\int^\beta_0d\tau\int d^3r\Bigg[\psi^\dag(\boldsymbol{r},\tau)\left(\partial_\tau-\mu-\dfrac{\nabla^2}{2m}\right)\psi(\boldsymbol{r},\tau)\Bigg.\nonumber\\
	&\Bigg.+\sum^3_{i,j=1}\dfrac{\mu_0d^2_m}{8\pi}\int d^3r^\prime\,\hat{e}_i\hat{e}_j\,U_{ij}(\boldsymbol{r}-\boldsymbol{r}^\prime)\left|\psi(\boldsymbol{r},\tau)\right|^2\left|\psi(\boldsymbol{r}^\prime,\tau)\right|^2\Bigg.\nonumber\\
	&\Bigg.+\dfrac{g}{2}\left|\psi(\boldsymbol{r},\tau)\right|^4\Bigg].
\end{flalign}
Parameters $\psi^{(\dag)}(\boldsymbol{r},\tau)$ represent bosonic fields, $\beta=T^{-1}$ is the inverse temperature, the coupling constant $g$ denotes the strength of the purely short-range interactions, parameters $\mu_0$ and $d_m$ are the bare magnetic permeability and
the magnitude of the dipole moment, respectively, while their product $\mu_0d^2_m$ is the strength of the dipole-dipole interactions. The symbol $\hat{e}_i$ stands for the 
$i$-th component of the unit vector along the dipole axis. The indices $\{i,j\}$ run through the permittable directions for the dipole moments, i.e. $x\equiv 1,\,y\equiv 2,\,z\equiv 3$. The three-dimensional dipole potential $U_{ij}(\boldsymbol{r}-\boldsymbol{r}^\prime)$ assumes the form
\begin{equation}
	\label{Uij}
	U_{ij}({\bf r}-{\bf r}')=\frac{({\bf r}-{\bf r}')^2\delta_{ij}
		-3({\bf r}-{\bf r}')_i({\bf r}-{\bf r}')_j}{|{\bf r}-{\bf r}'|^5},
\end{equation}
and the corresponding interaction in the square brackets in Eq.~\eqref{eq:ActionForBosonicDipolarGas} can be re-written as
\pagebreak
\begin{flalign}\label{eq:DipoleDipoleInteractionRewritten}
	&\sum^3_{i,j=1}\int d^3r^\prime\,\hat{e}_i\hat{e}_j\,U_{ij}(\boldsymbol{r}-\boldsymbol{r}^\prime)\left|\psi(\boldsymbol{r},\tau)\right|^2\left|\psi(\boldsymbol{r}^\prime,\tau)\right|^2\nonumber\\
	&=-\frac{4\pi|\psi(\boldsymbol{r},\tau)|^4}{3}+\int d^3r'\dfrac{\hat{\bf e}\cdot\nabla|\psi(\tau,{\bf r})|^2\hat{\bf e}\cdot\nabla'|\psi(\tau,{\bf r}')|^2}{|{\bf r}-{\bf r}'|}.
\end{flalign}
Consequently, the coupling constant $g$ for the purely short-range interactions in Eq.~\eqref{eq:ActionForBosonicDipolarGas} is shifted due to the presence of the short-range part of the dipole-dipole interactions proportional to the term $|\psi(\boldsymbol{r},\tau)|^4$ in Eq.~\eqref{eq:DipoleDipoleInteractionRewritten}. Therefore, we may define the following \textit{effective} coupling constant for short-range interactions
\begin{equation}\label{eq:RenormalizedCouplingConstantLocalDensityDensityInteractions}
	\widetilde{g}:=g-\dfrac{\mu_0d^2_m}{3}.
\end{equation}
The latter expression suggests that, depending on the relative strength of parameters $g$ and $\mu_0d^2_m$, the coupling constant $\widetilde{g}$ can potentially be tuned from positive to negative values, thus generating short-range interactions which can be either repulsive or attractive in nature.
\section{Effective interaction at zero temperature}\label{sec:ZeroTemperature}
To test whether such a variability occurs throughout the entire interacting regime at zero temperature $(T=0)$, we employ the Wilsonian renormalization-group (RG) scheme \cite{Herbut2007,Goldenfeld2018}. Given a characteristic length scale $L$ and the dynamic critical exponent $z=2$ \cite{Hohenberg1977}, the engineering dimensions of the coupling constants for purely short-range and dipole-dipole interactions in Eq.~\eqref{eq:ActionForBosonicDipolarGas} are $[g]=[\mu_0d^2_m]=L^{-1}$. Therefore, from an RG perspective, both interactions are irrelevant perturbations at three spatial dimensions. Without violating generality, we choose to perform the subsequent analysis in \textit{fixed} orientation of the dipole moments, i.e. $\hat{\boldsymbol{e}}=\hat{\boldsymbol{z}}$. Then, Eq.~\eqref{eq:ActionForBosonicDipolarGas} in momentum-frequency domain becomes
\begin{flalign}\label{eq:ActionForBosonicDipolarGasRewritten}
	&S=\sum_{\Omega}\int\dfrac{d^3q}{\beta(2\pi)^3}\psi^\dagger(\boldsymbol{q},i\Omega)G^{-1}(\boldsymbol{q},i\Omega)\psi(\boldsymbol{q},i\Omega)+V,
\end{flalign}
where the introduced bosonic Matsubara Green's function is $G(\boldsymbol{q},i\Omega)=\left(-i\Omega-\mu+q^2/2m\right)^{-1}$ and the vertex term $V$ reads
\begin{flalign}\label{eq:Vertex}
    &V=\sum_{\Omega_{1,\dots,4}}\int\dfrac{d^3q_{1,\dots,4}}{\beta^3(2\pi)^9}\delta_{\Omega_1+\Omega_3,\,\Omega_2+\Omega_4}\delta(q_1-q_2+q_3-q_4)\times\nonumber\\
    &\chi(\cos\theta_{\boldsymbol{q}_1-\boldsymbol{q}_2})\psi^\dagger(\boldsymbol{q}_1,i\Omega_1)\psi(\boldsymbol{q}_2,i\Omega_2)\psi^\dagger(\boldsymbol{q}_3,i\Omega_3)\psi(\boldsymbol{q}_4,i\Omega_4).
\end{flalign}
For short-hand convenience we have introduced the coupling constant $\chi(\cos\theta_{\boldsymbol{q}_1-\boldsymbol{q}_2})=g_0+g_d(3\cos^2\theta_{\boldsymbol{q}_1-\boldsymbol{q}_2}-1)$ in terms of the rescaled coupling constants $g_0=g/2$ and $g_d=\mu_0d^2_m/6$, where $\theta_{\boldsymbol{q}_1-\boldsymbol{q}_2}$ is the angle between vectors $\boldsymbol{q}_1$ and $\boldsymbol{q}_2$ \cite{Jackson2003}. We facilitate the RG analysis in $d=2+\epsilon$ spatial dimensions, where the real-valued parameter $\epsilon$ acts as an \textit{expansion parameter} exerting control over the generated vertex corrections to the coupling constants $g_0$ and $g_d$. Denoting the momentum UV cutoff by $\Lambda$, we use the radial component of momentum $\boldsymbol{q}$, $q=|\boldsymbol{q}|$, for defining the successive RG momentum shells, namely $\Lambda/\ell<q<\Lambda$ with $1<\ell<\infty$ being the dimensionless scaling parameter. The angular part of the vertex corrections is calculated at three spatial dimensions. The Wilsonian RG scheme is initiated by splitting the bosonic fields in Eq.~\eqref{eq:ActionForBosonicDipolarGasRewritten} into low- and high-momentum modes reading, respectively,
\begin{figure*}[t]
	\includegraphics[width=0.9\textwidth]{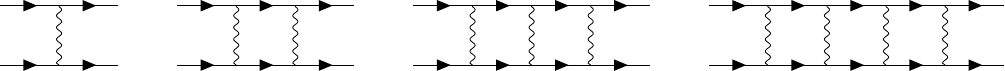}
	\caption{The first four orders of ladder diagrams contributing to the renormalization of the coupling constants $g_0$ and $g_d$. The straight lines with an arrow denote the Matsubara Green's function for the non-interacting Bose gas derived from Eq.~\eqref{eq:ActionForBosonicDipolarGasRewritten}, whereas the wavy lines refer to the total interaction vertex given in Eq.~\eqref{eq:Vertex}.}
\label{fig:LadderDiagram}
\end{figure*}
\begin{equation}
	\psi^{(\dagger)}= \left\{
	\begin{array}{ll}
		\psi^{(\dagger)}_>, & \dfrac{\Lambda}{\ell}\leq q\leq\Lambda,\\
		\psi^{(\dagger)}_<, & 0\leq q\leq\dfrac{\Lambda}{\ell}.
	\end{array} 
	\right.
\end{equation}
Subsequently, we integrate out the high-momentum modes by expanding the part of the partition function involving the latter type of fields around the Gaussian fixed-point $g^*_0=g^*_d=0$. Such an expansion is expressed in terms of statistical averages of high-momentum modes giving rise to, in principle, self-energy as well as vertex corrections. However, as a consequence of the zero-temperature limit of the Bose-Einstein distribution function in the absence of a condensate, self-energy corrections are zero to all orders in the considered diagrams. Regarding corrections to the bare vertex $V_<$ of low-momentum modes, the only non-trivial contribution arises from the infinite series of ladder diagrams shown in Fig.~\ref{fig:LadderDiagram}. Therefore, the aforementioned expansion of statistical averages takes the form
\begin{equation}\label{eq:PerturbationSeries}
	\Delta V_<=-\dfrac{\langle V^2\rangle_>}{2!}+\dfrac{\langle V^3\rangle_>}{3!}-\dfrac{\langle V^4\rangle_>}{4!}+\dots\,.
\end{equation}
The terms $\langle V^2\rangle_>$, $\langle V^3\rangle_>$, $\langle V^4\rangle_>$ correspond, respectively, to the second, third and fourth order of ladder diagrams shown in Fig.~\eqref{fig:LadderDiagram}. They write
\begin{flalign}\label{eq:OneLoopCorrectionFinal}
    &\dfrac{\langle V^2\rangle_>}{2!V_<}=\dfrac{m}{2\pi^2}\Lambda^{d-2}\text{ln}\ell\int^{1}_{-1}dx_1\,\chi^2(x_1),&
\end{flalign}
\begin{flalign}\label{eq:TwoLoopCorrectionFinal}
    &\dfrac{\langle V^3\rangle_>}{3!V_<}=\left(\dfrac{m}{2\pi^2}\Lambda^{d-2}\text{ln}\ell\right)^2\int^{1}_{-1}dx_1\int^{1}_{-1}dx_2\,\chi(x_1)\,\chi(x_2)\times\nonumber\\
    &\qquad\qquad\Bigg(g_0-g_d+g_d\dfrac{3|x_1-x_2|}{2}\Bigg),&
\end{flalign}
and
\begin{flalign}\label{eq:ThreeLoopCorrectionFinal}
    &\dfrac{\langle V^4\rangle_>}{4!V_<}=\left(\dfrac{m}{2\pi^2}\Lambda^{d-2}\text{ln}\ell\right)^3\int^{1}_{-1}dx_1\int^{1}_{-1}dx_2\int^{1}_{-1}dx_3\,\chi(x_1)\times\nonumber\\
    &\quad\chi(x_3)\Bigg(g_0-g_d+g_d\dfrac{3|x_1-x_2|}{2}\Bigg)\Bigg(g_0-g_d+g_d\dfrac{3|x_2-x_3|}{2}\Bigg).&
\end{flalign}
Details for the derivation of Eqs.~\eqref{eq:OneLoopCorrectionFinal}--\eqref{eq:ThreeLoopCorrectionFinal} are given in Appendix \ref{sec:RenormalizationGroup}. Considering the pattern of renormalization emerging from Eqs.~\eqref{eq:OneLoopCorrectionFinal}--\eqref{eq:ThreeLoopCorrectionFinal}, the series of statistical averages in Eq.~\eqref{eq:PerturbationSeries} assumes the \textit{closed-form} expression
\begin{flalign}
	\dfrac{\Delta V_<}{V_<}=&\sum^{\infty}_{L=1}\left(-\dfrac{m\Lambda^{d-2}}{2\pi^2}\text{ln}\ell\right)^L\int^1_{-1}dx_1\chi(x_1)\Bigg[\prod^L_{i\geq2}\int^{1}_{-1}dx_i\times\nonumber\\
    &\left(g_0-g_d+g_d\dfrac{3|x_{i-1}-x_i|}{2}\right)\Bigg]\chi(x_L),
\end{flalign}
where $L$ is the number of loops characterizing a particular order of ladder diagrams. Upon introducing the dimensionless quantities $\bar{\psi}^{(\dag)}=\psi^{(\dag)}b^{-7/2}$, $\bar{\mu}=\mu b^2$, $\bar{g}_0=g_0 b^{-\epsilon}$ and $\bar{g}_d=g_d b^{-\epsilon}$ with $b=\ell/\Lambda$, the renormalized action for the low-momentum modes becomes self-similar to Eq.~\eqref{eq:ActionForBosonicDipolarGasRewritten} to \textit{all} orders of ladder diagrams. Consequently, the recursion relations for the renormalization of the coupling constants $\bar{g}_0$ and $\bar{g}_d$ as functions of the scale transformations read
\begin{flalign}\label{eq:RecursionRelations}
	\bar{g}_0(\ell)=&\bar{g}_0(1-\epsilon\,\text{ln}\ell)+\left.\dfrac{\Delta V_<}{V_<}\right\vert^{\Lambda\to1}_{g_{0,d}\to\bar{g}_{0,d}},\nonumber\\
    \bar{g}_d(\ell)=&\bar{g}_d(1-\epsilon\,\text{ln}\ell).
\end{flalign}
Setting $\bar{g}_0(\ell)=\bar{g}_0$ and $\bar{g}_d(\ell)=\bar{g}_d$ in Eqs.~\eqref{eq:RecursionRelations}, we find that the unique solution at three spatial dimensions is the non-interacting (Gaussian) fixed point, $\bar{g}_0^*=\bar{g}_d^*=0$. Moreover, since the coupling constant $\bar{g}_d$ preserves its engineering dimension to all orders of ladder diagrams, the corresponding interaction appears only as an irrelevant perturbation throughout the entire interaction regime. To lowest diagrammatic order, those two conclusions qualitatively coincide with the results provided in Ref.~\cite{Pietil2011} regarding dipolar spin-1 Bose gases. The fact that the coupling constant $\bar{g}_d$ has a negative engineering dimension at all orders implies that the dipole-dipole interaction can be discarded \textit{ab initio}, i.e.~at the level of the action given in Eq.~\eqref{eq:ActionForBosonicDipolarGasRewritten} or by setting $\bar{g}_d=0$ in the recursion relation for $\bar{g}_0(\ell)$. Doing the latter, one recovers the \textit{exact} renormalization-group equation for the coupling constant $\bar{g}_0$ in $d=2+\epsilon$ spatial dimensions first derived in Ref.~\cite{Uzunov1981}\footnote{We note a sign difference among Eq.~\eqref{eq:UzunovsResult} in the present work and Eqs.~(33), (37) in Ref.~\cite{Kaplan2005} when the freely controlled parameters are set to zero. We claim that the quadratic term in the respective coupling constants in Eqs.~(33) and (37) in Ref.~\cite{Kaplan2005} should be accompanied by a \textit{plus} sign should the result agree with the summation of the geometric series of ladder diagrams calculated in Ref.~\cite{Uzunov1981}}
\begin{equation}\label{eq:UzunovsResult}
    \dfrac{d \bar{g}_0}{d\text{ln}\ell}=-\epsilon\left[\bar{g}_0+\dfrac{d\Gamma(-d/2)}{2^{d+1}\pi^{d/2}}\bar{g}^2_0\right].
\end{equation}
Due to the positiveness of the coupling constant $\bar{g}_0$ across all length scales, a non-trivial solution to Eq.~\eqref{eq:UzunovsResult} exists only for spatial dimension $d<2$. In that case, the fixed-point value reads $\bar{g}_0^*=-2^{d+1}\pi^{d/2}/d\Gamma(-d/2)$ and it corresponds to a quantum critical point triggering the onset of a superfluid phase described by a Bose-Einstein condensate \cite{Nogueira2006}. In three spatial dimensions, no such fixed point exists and the \textit{ideal} Bose gas is the admittable ground-state configuration of the dipolar Bose gas at zero temperature.
\section{Three-dimensional dipolar Bose gas in the large-$N$ limit at finite temperatures}\label{sec:LargeNAnalysis}
To elucidate the interplay between purely short-range and dipole-dipole interactions in three spatial dimensions at finite temperatures, we employ the large-$N$ method defined by taking the number $N$ of flavors of bosonic fields to infinity $(N\to\infty)$ while keeping the combination of parameters $Ng$ and $N\mu_0d^2_m$ fixed \cite{Moshe2003}. The latter implies that the involved coupling constants fall within the \textit{weak-coupling regime} because they individually satisfy the limits $g\to0$ and $\mu_0d^2_m\to0$. The purpose of the present section is to derive analytical estimations for the energy spectrum and the shift of the critical temperature $T_c$ in the presence of aforementioned interactions. $T_c$ is defined as the temperature below which the zero-momentum state is starting to be occupied by a finite number of particles thus yielding a finite density for the Bose-Einstein condensate \cite{Leggett2006}.
\subsection{$N$-flavored bosonic fields and saddle-point approximation}\label{sec:SPA}
Considering Eqs.~\eqref{eq:ActionForBosonicDipolarGas}--\eqref{eq:RenormalizedCouplingConstantLocalDensityDensityInteractions}, we perform a Hubbard-Stratonovitch transformation for the effective short-range interaction and the long-range part of dipole-dipole interaction using the real scalar fields $\lambda(\boldsymbol{r},\tau)$ and $\phi(\boldsymbol{r},\tau)$, respectively. Then, introducing $N$ flavors of bosonic fields, we integrate out $(N-1)$ bosonic fields to find the following effective action for the remaining bosonic field $\psi^{(\dagger)}(\boldsymbol{r},\tau)\equiv\psi^{(\dagger)}_N(\boldsymbol{r},\tau)$ 
\begin{flalign}\label{eq:ActionForOneBosonicFieldsAfterIntegratingOut(N-1)BosonicFields}
	&S_{\text{eff}}=\int^\beta_0d\tau\int d^3r\Bigg[\dfrac{\lambda^2(\boldsymbol{r},\tau)}{2\widetilde{g}}+\dfrac{\Big(\nabla \phi(\boldsymbol{r},\tau)\Big)^2}{2\mu_0d^2_m}\Bigg.\nonumber\\
	&\Bigg.+\psi^\dag(\boldsymbol{r},\tau)\Bigg(\partial_\tau-\mu-\dfrac{\nabla^2}{2m}\Bigg)\psi(\boldsymbol{r},\tau)\Bigg.\nonumber\\
	&\Bigg.+\psi^\dag(\boldsymbol{r},\tau)\Bigg(i\lambda(\boldsymbol{r},\tau)+i\nabla\phi(\boldsymbol{r},\tau)\cdot\hat{\boldsymbol{e}}\Bigg)\psi(\boldsymbol{r},\tau)\Bigg.\nonumber\\
	&\Bigg.+(N-1)\int^\beta_0d\tau^\prime\int d^3r^\prime\,\text{Tr}\,\text{ln}\,G^{-1}(\boldsymbol{r},\tau;\boldsymbol{r}^\prime,\tau^\prime)\Bigg],
\end{flalign}
where the two-point bosonic Matsubara Green's function reads
\begin{flalign}
	&G(\boldsymbol{r},\tau;\,\boldsymbol{r}^\prime,\tau^\prime)=\Bigg[\Bigg(\partial_\tau-\mu-\dfrac{\nabla^2}{2m}\Bigg)\delta(\boldsymbol{r}-\boldsymbol{r}^\prime)\delta(\tau-\tau^\prime)\Bigg.\nonumber\\
	&\Bigg.+i\lambda(\boldsymbol{r}-\boldsymbol{r}^\prime,\tau-\tau^\prime)+i\nabla\phi(\boldsymbol{r}-\boldsymbol{r}^\prime,\tau-\tau^\prime)\cdot\hat{\boldsymbol{e}}\Bigg]^{-1}.
\end{flalign}
A first attempt to derive estimations for the critical temperature $T_c$ and the condensate particle density $n_0$ is via the minimization of the action $S_{\text{eff}}$ in terms of the constant-field replacements  \cite{Weichman1988}
\begin{flalign}
	\psi^{(\dagger)}(\boldsymbol{r},\tau)\to\psi^{(*)}_0,\quad\phi(\boldsymbol{r},\tau)\to\phi_0,\quad i\lambda(\boldsymbol{r},\tau)\to\lambda_0.
\end{flalign}
That is the saddle-point approximation. The corresponding action is
\begin{flalign}\label{eq:ActionSPA}
	&S^\text{SPA}=(N-1)\int^\beta_0d\tau\int d^3r\,\text{ln}\,G^{-1}(\boldsymbol{r},\tau;\boldsymbol{r},\tau)\nonumber\\
	&+\beta V\left[|\psi_0|^2(-\mu+\lambda_0)-\dfrac{\lambda^2_0}{2\widetilde{g}}\right],
\end{flalign}
and the saddle-point equations write
\begin{flalign}\label{eq:EquationsOfMotion}
	\dfrac{\delta S^\text{SPA}}{\delta \lambda_0}\stackrel{}{=}0,\qquad
	\dfrac{\delta S^\text{SPA}}{\delta\phi_0}\stackrel{}{=}0,\qquad
	\dfrac{\delta S^\text{SPA}}{\delta\psi_0}\stackrel{}{=}0.
\end{flalign}
Eqs.~\eqref{eq:ActionSPA}--\eqref{eq:EquationsOfMotion} essentially describe the dynamics of an ideal Bose gas, where the impact of interactions amounts to a mere shift of the chemical potential \cite{Andersen2004}. Therefore, for temperatures below the critical one $(T<T_c)$, the ground-state configuration of the dipolar Bose gas is a Bose-Einstein condensate characterized by a non-zero condensate particle density $n_0(T):=|\psi_0|^2/N$ (we added the argument $T$ to signify that the condensate density is, in principle, temperature-dependent). From Eq.~\eqref{eq:EquationsOfMotion}, the saddle-point equations yield
\begin{flalign}
	\lambda_0=\mu,\qquad|\psi_0|^2=\dfrac{\mu}{\widetilde{g}}-(N-1)\left(\dfrac{mT}{2\pi}\right)^{3/2}\zeta(3/2).
\end{flalign}
The total particle density $n$ in the presence of large number of $N$-flavored bosonic fields $(N\to\infty)$ is then estimated to be \cite{FetterWalecka}
\begin{flalign}\label{eq:ParticleDensityThermodynamicDefinition}
	n=&\dfrac{T}{VN}\dfrac{\partial \text{ln}\mathcal{Z}}{\partial\mu}= n_0(T)+n^0_B(T),
\end{flalign}
where the \textit{non-condensate} particle density of an ideal Bose gas at the saddle point $n^0_B(T)$ is
\begin{equation}\label{eq:NonCondensateDensityIdealBosonicGas}
	n^0_B(T)=\left(\dfrac{mT}{2\pi}\right)^{3/2}\zeta(3/2).
\end{equation}
Therefore, solving Eq.~\eqref{eq:ParticleDensityThermodynamicDefinition} for $n_0(T)$, we arrive at the result
\begin{flalign}\label{eq:CondensateDensityIdealBosonicGas}
	n_0(T)=n\left[1-\left(\dfrac{T}{T^{(0)}_c}\right)^{3/2}\right],
\end{flalign}
where $T^{(0)}_c$ is the estimation of the critical temperature at the saddle point given by the expression
\begin{equation}\label{eq:CriticalTemperatureIdealBosonicGas}
	T^{(0)}_c=\dfrac{2\pi}{m}\left(\dfrac{n}{\zeta(3/2)}\right)^{2/3}.
\end{equation}
\subsection{Beyond saddle-point approximation: $1/N$ corrections}
Going beyond the saddle-point approximation, we introduce following fluctuation terms to the previously introduced constant fields
\begin{flalign}
	\psi^{(\dagger)}(\boldsymbol{r},\tau)&\to\psi^{(*)}_0+\widetilde{\psi}^{(\dag)}(\boldsymbol{r},\tau),\nonumber\\
	\phi(\boldsymbol{r},\tau)&\to\phi_0+\widetilde{\phi}(\boldsymbol{r},\tau),\nonumber\\
	i\lambda(\boldsymbol{r},\tau)&\to\lambda_0+i\widetilde{\lambda}(\boldsymbol{r},\tau).
\end{flalign}
The action in Eq.~\eqref{eq:ActionForOneBosonicFieldsAfterIntegratingOut(N-1)BosonicFields} then becomes
\begin{flalign}\label{eq:ActionForOneBosonicFieldWithLargeNCorrections}
	S_{\text{eff}}=\,&S^\text{SPA}\nonumber\\
	&+\int^\beta_0d\tau\int d^3r\,\Bigg[\dfrac{\widetilde{\lambda}^2(\boldsymbol{r},\tau)}{2\widetilde{g}}+\dfrac{\Big(\nabla \widetilde{\phi}(\boldsymbol{r},\tau)\Big)^2}{2\mu_0d^2_m}\Bigg.\nonumber\\
	&+\Bigg.\widetilde{\psi}^\dagger(\boldsymbol{r},\tau)\Bigg(\partial_\tau-\mu-\dfrac{\nabla^2}{2m}\Bigg)\widetilde{\psi}(\boldsymbol{r},\tau)\Bigg.\nonumber\\
    &+\Bigg.i\Big(\psi^*_0\widetilde{\psi}(-\boldsymbol{r},-\tau)+c.c.\Big)\Big(\widetilde{\lambda}(\boldsymbol{r},\tau)+\nabla\cdot\hat{\boldsymbol{e}}\,\widetilde{\phi}(\boldsymbol{r},\tau)\Big)\Bigg.\nonumber\\
	&+\Bigg.(N-1)\int^\beta_0d\tau^\prime\int d^3r^\prime\,\text{Tr}\,\text{ln}\,G^{-1}(\boldsymbol{r},\tau;\boldsymbol{r}^\prime,\tau^\prime)\Bigg].
\end{flalign}
To construct a Gaussian-like effective theory for the fluctuating part of the bosonic field, $\widetilde{\psi}^\dag(\boldsymbol{r},\tau)$, we expand the term $\text{Tr}\,\text{ln}\,G^{-1}(\boldsymbol{r},\tau;\boldsymbol{r}^\prime,\tau^\prime)$ in Eq.~\eqref{eq:ActionForOneBosonicFieldWithLargeNCorrections} to second order in the fluctuation terms $\widetilde{\phi}(\boldsymbol{r},\tau)$ and $\widetilde{\lambda}(\boldsymbol{r},\tau)$. Subsequently, upon integrating out the latter two fields and introducing the Nambu representation $\mathbb{\Psi}^\dag(\boldsymbol{q},i\Omega)=\left[\widetilde{\psi}^\dag(\boldsymbol{q},i\Omega)\quad\widetilde{\psi}(-\boldsymbol{q},-i\Omega)\right]$, we obtain the following action
\begin{flalign}\label{eq:EffectiveActionForBosonicDipolarGas}
	S_\text{eff, G}\approx &S^\text{SPA}+\dfrac{1}{2}\sum^\prime_{\Omega}\sum^\prime_{\boldsymbol{q}}\mathbb{\Psi}^\dagger(\boldsymbol{q},i\Omega)\mathbb{G}^{-1}(\boldsymbol{q},i\Omega)\mathbb{\Psi}(\boldsymbol{q},i\Omega),
\end{flalign}
where we have discarded terms contributing to the free energy. The primes denote that the zero component in both summations is excluded. The symbol $\mathbb{G}^{-1}(\boldsymbol{q},i\Omega)$ represents the inverse Matsubara Green's function in Nambu representation expressed in matrix form as
\begin{flalign}\label{eq:InverseNambuPropagatorMatrix}
	\mathbb{G}^{-1}(\boldsymbol{q},i\Omega)=\begin{bmatrix}
		G^{-1}_{\widetilde{\psi}^\dag\widetilde{\psi}}(\boldsymbol{q},i\Omega) & G^{-1}_{\widetilde{\psi}^\dag\widetilde{\psi}^\dag}(\boldsymbol{q},i\Omega)\\
		G^{-1}_{\widetilde{\psi}\widetilde{\psi}}(\boldsymbol{q},i\Omega) & G^{-1}_{\widetilde{\psi}\widetilde{\psi}^\dag}(\boldsymbol{q},i\Omega)
	\end{bmatrix}
\end{flalign}
with constituent elements
\begin{flalign}
	G^{-1}_{\widetilde{\psi}^\dag\widetilde{\psi}}(\boldsymbol{q},i\Omega)=&\left[G^{(0)}_{\widetilde{\psi}^\dag\widetilde{\psi}}(\boldsymbol{q},i\Omega)\right]^{-1}+\Sigma_{\widetilde{\psi}^\dag\widetilde{\psi}}(\boldsymbol{q},i\Omega),\nonumber\\
	G^{-1}_{\widetilde{\psi}^\dag\widetilde{\psi}^\dag}(\boldsymbol{q},i\Omega)=&\left[G^{-1}_{\widetilde{\psi}\widetilde{\psi}}(\boldsymbol{q},i\Omega)\right]^\dag=\Sigma_{\widetilde{\psi}^\dag\widetilde{\psi}^\dag}(\boldsymbol{q},i\Omega),\nonumber\\
	G^{-1}_{\widetilde{\psi}\widetilde{\psi}^\dag}(\boldsymbol{q},i\Omega)=&\,G^{-1}_{\widetilde{\psi}^\dag\widetilde{\psi}}(-\boldsymbol{q},-i\Omega).
\end{flalign}
The symbol $G^{(0)}_{\widetilde{\psi}^\dag\widetilde{\psi}}(\boldsymbol{q},i\Omega)$ denotes the \textit{non-interacting} particle Matsubara Green's function writing
\begin{flalign}\label{eq:ParticlePropagatorIdealBosonicGas}
	G^{(0)}_{\widetilde{\psi}^\dag\widetilde{\psi}}(\boldsymbol{q},i\Omega)=\left[-i\Omega+\lambda_0-\mu+\dfrac{q^2}{2m}\right]^{-1}.
\end{flalign}
The particle self-energy $\Sigma(\boldsymbol{q},i\Omega)$ is
\begin{flalign}\label{eq:ParticleSelfEnergy}
    \Sigma_{\widetilde{\psi}^\dag\widetilde{\psi}}(\boldsymbol{q},i\Omega)=&|\psi_0|^2\Gamma(\boldsymbol{q},i\Omega)\nonumber\\
    +&\sum^\prime_{\omega}\sum^\prime_{\boldsymbol{k}}\Gamma(\boldsymbol{k},i\omega)G_{\widetilde{\psi}^\dag\widetilde{\psi}}(\boldsymbol{k}+\boldsymbol{q},i\omega+i\Omega),
\end{flalign}
whereas the anomalous self-energy is
\begin{flalign}
    \Sigma_{\widetilde{\psi}^\dag\widetilde{\psi}^\dag}(\boldsymbol{q},i\Omega)=&
    (\psi_0)^2\Gamma(\boldsymbol{q},i\Omega)\nonumber\\
    +&\sum^\prime_{\omega}\sum^\prime_{\boldsymbol{k}}\Gamma(\boldsymbol{k},i\omega)G_{\widetilde{\psi}^\dag\widetilde{\psi}^\dag}(\boldsymbol{k}+\boldsymbol{q},i\omega+i\Omega).
\end{flalign}
The effective vertex function $\Gamma(\boldsymbol{q},i\Omega)$ reads
\begin{flalign}\label{eq:EffectiveDensityDensityCorrelationFunction}
	\Gamma(\boldsymbol{q},i\Omega)=\dfrac{\widetilde{g}+\mu_0d^2_m(\hat{\boldsymbol{q}}\cdot\hat{\boldsymbol{e}})^2}{1-N\left[\mu_0d^2_m(\hat{\boldsymbol{q}}\cdot\hat{\boldsymbol{e}})^2+\widetilde{g}\right]\Pi(\boldsymbol{q},i\Omega)},
\end{flalign}
and the bosonic polarization function is
\begin{flalign}\label{eq:PolarizationFunction}
    \Pi(\boldsymbol{q},i\Omega)=T\sum_{i\omega}\int\dfrac{d^3k}{(2\pi)^3}G(\bold{k},i\omega)G(\bold{k}+\boldsymbol{q},i\omega+i\Omega),
\end{flalign}
where $G(\bold{k},i\omega)$ is the Matsubara Green's function introduced in Sec.~\ref{sec:ZeroTemperature}. Upon inverting the matrix in Eq.~\eqref{eq:InverseNambuPropagatorMatrix}, one obtains the \textit{full} particle Matsubara Green's function
\begin{flalign}\label{eq:ParticlePropagator}
	&G_{\widetilde{\psi}^\dag\widetilde{\psi}}(\boldsymbol{q},i\Omega)=\dfrac{G^{-1}_{\widetilde{\psi}\widetilde{\psi}^\dag}(\boldsymbol{q},i\Omega)}{\text{det}\,\mathbb{G}^{-1}(\boldsymbol{q},i\Omega)}.
\end{flalign}
In the forthcoming section, we use the full particle Matsubara Green's function $G_{\widetilde{\psi}^\dag\widetilde{\psi}}(\boldsymbol{q},i\Omega)$ to derive an estimation for the shift of the critical temperature $T_c$ in the presence of $1/N$ corrections for the purely short-range and dipole-dipole interactions.
\section{Shift of the critical temperature in the large-$N$ limit}\label{sec:ShiftCriticalTemperature} 
We introduce the shift in the critical temperature, $\Delta T_c=T^{(N)}_c-T^{(0)}_c$, where $T^{(N)}_c$ is the estimation for the critical temperature in the presence of $1/N$ corrections. To leading order in the involved coupling constants, the quantity $\Delta T_c$ can be estimated via the shift of the non-condensate particle density $n_B(T)$ from its saddle-point estimation $n^0_B(T)$ at the critical temperature $T^{(N)}_c$ \cite{Baym1999,Baym2001}:
\begin{flalign}\label{eq:CriticalTemperatureShiftRelatedToCriticalDensityShift}
	\dfrac{\Delta T_c}{T^{(0)}_c}=-\dfrac{2}{3}\dfrac{n_B(T^{(N)}_c)-n^0_B(T^{(N)}_c)}{n^0_B(T^{(N)}_c)}.
\end{flalign}
The non-condensate particle density $n_B(T)$ is determined from the expression \cite{FetterWalecka}
\begin{flalign}\label{eq:NonCondensateDensity}
	&n_B(T)=-T\sum_{i\Omega}\int\dfrac{d^3q}{(2\pi)^3}G_{\widetilde{\psi}^\dagger\widetilde{\psi}}(\boldsymbol{q},i\Omega).
\end{flalign}
Since the condensate part of the particle self-energy, $|\psi_0|^2\Gamma(\boldsymbol{q},i\Omega)$, vanishes at the critical temperature $T^{(N)}_c$, the contribution of the zero-frequency full particle Matsubara Green's function $G_{\widetilde{\psi}^\dagger\widetilde{\psi}}(\boldsymbol{q},0)$ to Eq.~\eqref{eq:CriticalTemperatureShiftRelatedToCriticalDensityShift} possesses infrared divergences \cite{Baym1999,Baym2001}. Therefore in Eq.~\eqref{eq:NonCondensateDensity}, one may neglect any contribution from the Green's functions $G_{\widetilde{\psi}^\dagger\widetilde{\psi}}(\boldsymbol{q},i\Omega\neq0)$ as being subdominant to leading order in the involved coupling constants. Furthermore, as a function of temperature $T$ and chemical potential $\mu$, the zero-frequency contribution exhibits a singularity when a thermal phase transition into a Bose-Einstein condensate takes place \cite{Patashinskii1964}. Such a singularity implies the following condition 
\begin{flalign}\label{eq:PatashinskiiCondition}
    \left.\left[G^{(0)}_{\widetilde{\psi}^\dag\widetilde{\psi}}(\boldsymbol{0},0)\right]^{-1}+\Sigma_{\widetilde{\psi}^\dag\widetilde{\psi}}(\boldsymbol{0},0)\right\vert_{|\psi_0|^2=0}=0.
\end{flalign}
In the thermodynamic limit, the expression for the shift of the critical temperature then takes the form
\pagebreak
\begin{flalign}\label{eq:CriticalTemperatureShiftExplicitForm}
	\dfrac{\Delta T_c}{T^{(0)}_c}=&\dfrac{8\pi\lambda}{3\zeta(3/2)}\int\dfrac{d^3q}{(2\pi)^3}\dfrac{2m\left[\Sigma_{\widetilde{\psi}^\dag\widetilde{\psi}}(\boldsymbol{q},0)-\Sigma_{\widetilde{\psi}^\dag\widetilde{\psi}}(\boldsymbol{0},0)\right]}{q^2}\nonumber\\
    &\left.\times\dfrac{1}{q^2+2m\left[\Sigma_{\widetilde{\psi}^\dag\widetilde{\psi}}(\boldsymbol{q},0)-\Sigma_{\widetilde{\psi}^\dag\widetilde{\psi}}(\boldsymbol{0},0)\right]}\right\vert_{|\psi_0|^2=0},
\end{flalign}
where the thermal wavelength $\lambda$ has been defined as \cite{Andersen2004}
\begin{equation}\label{eq:ThermalWavelength}
	\lambda=\sqrt{\dfrac{2\pi}{mT^{(N)}_c}}.
\end{equation}
We perform the integration over the involved momenta in Eq.~\eqref{eq:CriticalTemperatureShiftExplicitForm} taking into account terms to order $\mathcal{O}(1/N^2)$. The resulting shift of the critical temperature to leading order in the coupling constants $g$ and $\mu_0d^2_m$ is (see Appendix \ref{sec:ComputationShiftCriticalTempeerature} for details)
\begin{flalign}\label{eq:CriticalTemperatureShiftFinalResult}
	\dfrac{\Delta T_c}{T^{(0)}_c}&\approx\dfrac{m^2\lambda}{3\zeta(3/2)}\dfrac{g}{\pi}+\mathcal{O}(1/N).
\end{flalign}
Remarkably, the contribution from dipole-dipole interactions is vanishing, in contrast to the case of a three-dimensional Bose gas confined in spatially anisotropic harmonic traps \cite{Gaum2007,Krstajic2025}. Therefore, to leading order in $1/N$ corrections, the shift of the critical temperature in the homogeneous case is \textit{independent} from the strength of dipole-dipole interactions. Since the present calculation has been performed at fixed temperature $T^{(N)}_c$, the estimation given in Eq.~\eqref{eq:CriticalTemperatureShiftFinalResult} is equivalent to the estimation provided in Ref.~\cite{Baym2000} concerning a three-dimensional \textit{classical} gas with purely short-range interactions. To prove that statement, we first express the short-range coupling constant $g$ in Eq.~\eqref{eq:ActionForBosonicDipolarGas} in terms of the \textit{s-wave} scattering length $\alpha_s$ \cite{Andersen2004}
\begin{equation}
    g=\dfrac{4\pi\alpha_s}{m}.
\end{equation}
Upon performing the following transformation for the bosonic field $\psi^{(\dag)}$ in terms of two real scalar fields $\phi_1$ and $\phi_2$
\begin{equation}
    \psi^{(\dag)}=\sqrt{mT^{(N)}_c}\left(\phi_1+i\phi_2\right),
\end{equation}
Eq.~\eqref{eq:ActionForBosonicDipolarGas} can be mapped into a classical action at fixed temperature $\tau^{-1}=T^{(N)}_c$ involving the short-range coupling constant
\begin{equation}
    g^\text{classical}=\dfrac{8\pi^2\alpha_s}{\lambda^2}.
\end{equation}
In such a representation, Eq.~\eqref{eq:CriticalTemperatureShiftFinalResult} assumes the form
\begin{flalign}\label{eq:CriticalTemperatureShiftFinalResultScatteringLength}
	\dfrac{\Delta T^\text{classical}_c}{T^{(0)}_c}\approx&\dfrac{8\pi m^2n^{1/3}}{3\zeta(3/2)^{4/3}}\alpha_s+\mathcal{O}(1/N).
\end{flalign}
When $m=1$, Eq.~\eqref{eq:CriticalTemperatureShiftFinalResultScatteringLength} is identical to the estimation derived in Ref.~\cite{Baym2000}.
\section{Energy spectrum in the large-$N$ limit}~\label{sec:Spectrum}
Upon performing analytic continuation to the bosonic Matsubara frequency, $i\Omega\to\Omega+i0^+$, the energy spectrum is equal to the pole of the Matsubara Green's function given from the inversion of Eq.~\eqref{eq:InverseNambuPropagatorMatrix}. Henceforth, we neglect the non-condensate part of the particle self-energy given in Eq.~\eqref{eq:ParticleSelfEnergy} because it gives rise to contributions to order $\mathcal{O}(1/N^2)$. Using the saddle-point solution $\lambda_0=\mu$, the associated self-consistent equation reads
\begin{flalign}\label{eq:GeneralizedBogoliubovSpectrum}
	\Omega^2-\epsilon^2(q)-2Nn_0(T)\epsilon(q)\Gamma(\boldsymbol{q},\Omega)=0,
\end{flalign}
where we have introduced the non-interacting energy spectrum $\epsilon(q)=q^2/2m$ and used the correspondence $|\psi_0|^2\sim n_0(T)$ to denote the temperature dependence of the condensate particle density.
Eq.~\eqref{eq:GeneralizedBogoliubovSpectrum} is a generalized form of the Bogoliubov spectrum \cite{Bogolyubov1947}, since the effective density-density interaction, represented by the vertex function $\Gamma(\boldsymbol{q},\Omega)$, renormalizes the non-interacting energy spectrum $\epsilon(q)$ to order $\mathcal{O}(1/N^2)$ at finite temperatures. Inserting Eq.~\eqref{eq:EffectiveDensityDensityCorrelationFunction} to Eq.~\eqref{eq:GeneralizedBogoliubovSpectrum}, we write the self-consistent equation for the energy spectrum as
\begin{equation}\label{eq:GeneralizedBogoliubovSpectrumWithPolarizationFunctions}
	1=N\left[\mu_0d^2_m(\hat{\boldsymbol{q}}\cdot\hat{\boldsymbol{e}})^2+\widetilde{g}\right]\left[\Pi_0(\boldsymbol{q},\Omega)+\Pi(\boldsymbol{q},\Omega)\right],
\end{equation} 
where $\Pi_0(\boldsymbol{q},\Omega)$ is the polarization function for the condensate part of the bosonic dipolar gas \cite{Leggett2006}
\begin{equation}\label{eq:PolarizationFunctionCondensate}
	\Pi_0(\boldsymbol{q},\Omega)=\dfrac{2n_0(T)\epsilon(q)}{\Omega^2-\epsilon^2(q)}.
\end{equation}
We focus on the temperature interval $0\leq T<T_c$, since for temperatures beyond the critical one, the energy spectrum is expected to be purely imaginary thus lying in the strongly damped regime. Setting the chemical potential $\mu$ to zero (to signal the formation of a Bose-Einstein condensate), the self-consistent equation \eqref{eq:GeneralizedBogoliubovSpectrumWithPolarizationFunctions} assumes the form \cite{Szpfalusy1974}
\begin{flalign}\label{eq:GeneralizedBogoliubovSpectrumBelowTc}  
   &\dfrac{\epsilon(q)^2}{\Omega^2-\epsilon(q)^2}\int^{\infty}_{-\infty}dx\int^{(q\lambda^\prime/2)(\Omega/\epsilon(q)+1)}_{(q\lambda^\prime/2)(\Omega/\epsilon(q)-1)}dz\dfrac{2x}{e^{x^2}-1}\dfrac{1}{x-z}\nonumber\\
    &=\dfrac{4\pi q^3\xi^4_p(\hat{\boldsymbol{q}},T)}{N},
\end{flalign}
where we have defined the parameters 
\begin{flalign}\label{eq:Notations}
	&V(\hat{\boldsymbol{q}})=\mu_0d^2_m(\hat{\boldsymbol{q}}\cdot\hat{\boldsymbol{e}})^2+\widetilde{g},\qquad \xi(T)=\dfrac{mT}{4\pi n_0(T)},\nonumber\\
	&\xi_B(\hat{\boldsymbol{q}},T)=\dfrac{1}{\sqrt{4mV(\hat{\boldsymbol{q}})n_0(T)}},\qquad \lambda^\prime=\dfrac{\lambda}{2\sqrt{\pi}}.
\end{flalign}
$V(\hat{\boldsymbol{q}})$ denotes the strength of the polarization function, whereas $\xi_B(\hat{\boldsymbol{q}},T)$ $\Big(\xi(T)\Big)$ is the coherence length for the non-condensate part of bosonic particles (not) manifesting a Bogoliubov spectrum \cite{Leggett2006}. Therefore, the energy spectrum is shaped by the competition among the thermal wavelength $\lambda$ and the coherence lengths $\xi_B(\hat{\boldsymbol{q}},T)$ and $\xi(T)$. Considering the corresponding asymptotic forms for temperatures close but below the critical one \cite{Szpfalusy1974}
\begin{flalign}\label{eq:AsymptoticFormsCloseToTcThermalWavelengthCoherenceLengths}
	&\lambda|_{T\lessapprox T_c}=\dfrac{\lambda_c}{\sqrt{T/T_c}},\qquad \xi(T\lessapprox T_c)=0.679\lambda_c\dfrac{T/T_c}{1-(T/T_c)^{3/2}},\nonumber\\
	&\xi_B(\hat{\boldsymbol{q}},T\lessapprox T_c)=0.824\lambda^{3/2}_c\sqrt{\dfrac{2\pi}{mV(\hat{\boldsymbol{q}})}}\dfrac{1}{\sqrt{1-(T/T_c)^{3/2}}},
\end{flalign}
where $\lambda_c$ is a positive-valued constant, one would expect the following hierarchy of length scales based on the power-law singularity at $T=T_c$:
\begin{equation}
	\xi(T\lessapprox T_c)\gg\xi_B(\hat{\boldsymbol{q}},T\lessapprox T_c)\gg\lambda|_{T\lessapprox T_c}.
\end{equation}
In that case, the energy spectrum is either complex-valued or involves real-valued solutions with higher-order non-linear momentum terms. On the other hand, in the vicinity of zero temperature, the hierarchy of length scales reads
\begin{equation}
	\lambda|_{T\gtrapprox0}\gg\xi_B(\hat{\boldsymbol{q}},T\gtrapprox0)\gg\xi(T\gtrapprox0),
\end{equation}
and the non-condensate part of the dipolar Bose gas admits a Bogoliubov energy spectrum. However, the competition between the effective short-range and the long-range part of dipole-dipole interactions, inherently present in the coherence length $\xi_B(\hat{\boldsymbol{q}},T)$, might as well give rise to additional features regarding the shape of the energy spectrum. We investigate that possibility by exploring separately the cases for zero and finite temperatures.
\subsection{Zero temperature: $T=0$}
\begin{figure}[tb]
	\includegraphics[scale=0.7]{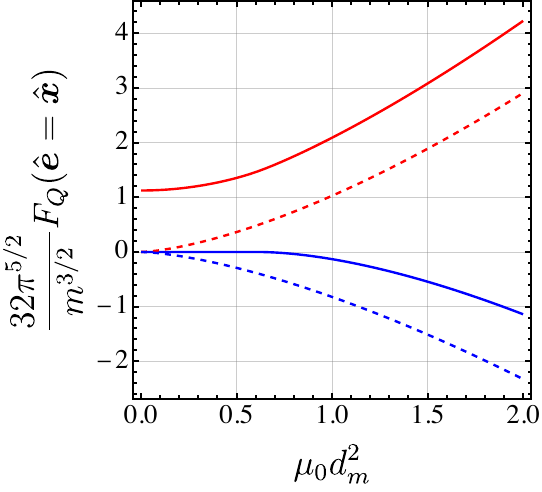}
	\caption{The real part (red-colored data) and imaginary part (blue-colored data) of the function $F(\hat{\boldsymbol{e}})$ given in Eq.~\eqref{eq:AngularDependentPartQuantumDepletion} are plotted against the strength of dipole-dipole interactions, $\mu_0d^2_m$, for two values of the strength of the purely short-range interactions: $g=0$ (dashed lines), $g=0.2$ (continuous lines). The orientation of the dipole moments is fixed along $\hat{x}$ coordination axis.}
	\label{fig:QuantumDepletion}
\end{figure}

In the present scenario, Eq.~\eqref{eq:GeneralizedBogoliubovSpectrumBelowTc} yields the expected Bogoliubov spectrum
\begin{flalign}\label{eq:BosonicSpectrumZeroTemperature}
	\Omega_{\pm,T=0}=\pm\sqrt{\epsilon(q)^2+2N\epsilon(q)n_0(T=0)V(\hat{\boldsymbol{q}})}.
\end{flalign}
The quantum depletion of the condensate is computed through the formula \cite{Nogueira2010}
\begin{flalign}
    &n=n_0(T=0)+\dfrac{1}{N}\int^{\infty}_{-\infty}\frac{d\Omega}{2\pi}\int\dfrac{d^3q}{(2\pi)^3}\dfrac{e^{i\Omega0^+}}{\Omega+i0^+-\Omega_{+,T=0}}.
\end{flalign}
Approximating the density of particles for the condensate part in Eq.~\eqref{eq:BosonicSpectrumZeroTemperature} with the total density of particles, i.e.~$n_0(T=0)\approx n$, we then arrive at the following formula for the density of the condensate states
\begin{flalign}
    &n_0(T=0)=n\left[1-n^{(Q)}_0\right].
\end{flalign}
The quantum depletion then reads
\begin{flalign}\label{eq:QuantumDepletion}
    n^{(Q)}_0=\dfrac{8}{3}\sqrt{\dfrac{Nn}{\pi}}F_Q(\hat{\boldsymbol{e}}),
\end{flalign}
where we have introduced the function
\begin{flalign}\label{eq:AngularDependentPartQuantumDepletion}
    F_Q(\hat{\boldsymbol{e}})=&\dfrac{m^{3/2}}{32\pi^{5/2}}\int^{2\pi}_0d\phi\int^{\pi}_0\sin\theta\,d\theta \,\Big[\widetilde{g}+\mu_0d^2_m\times\Big.\nonumber\\
    &\dfrac{\left(e_z\cos\theta+\sin\theta(e_x\cos\phi+e_y\sin\phi)\right)^2}{e^2_x+e^2_y+e^2_z}\Big]^{3/2}.
\end{flalign}
Upon setting $\mu_0d^2_m=0$ in Eq.~\eqref{eq:QuantumDepletion}, one recovers the quantum depletion of a Bose gas in the presence of purely short-range interactions \cite{Andersen2004}. In Fig.~\ref{fig:QuantumDepletion}, we plot the function $F(\hat{\boldsymbol{e}})$ in terms of the strengths of the interactions involved. Beyond a certain threshold, a non-zero value for the strength of dipole-dipole interactions leads the function $F(\hat{\boldsymbol{e}})$ to obtain a complex value. In physical terms, the nature of a complex-valued quantum depletion can be attributed to inelastic processes that result into non-conservation of total number of particles and the onset of non-Hermiticity \cite{Chin2010}. Such a phenomenological scenario is absent in a Bose gas with purely short-range interactions. We also note that the plotted data in Fig.~\ref{fig:QuantumDepletion} \textit{do not} depend on the orientation of the dipole moments, rather only on the relative strength between purely short-range and dipole-dipole interactions. The latter conclusion is in agreement with previous estimations regarding the quantum depletion of a dipolar Bose gas derived under the Bogoliubov approximation \cite{Lima2011,Boudjema2015}.
\par Returning to Eq.~\eqref{eq:BosonicSpectrumZeroTemperature}, we note that when the following condition is met
\begin{equation}\label{eq:AssumptionBosonicNonInteractingSpectrumAllTemperatures}
	(\hat{\boldsymbol{q}}\cdot\hat{\boldsymbol{e}})^2=\dfrac{1}{3}-\dfrac{g}{\mu_0d^2_m},
\end{equation}
the strength of the polarization function $V(\hat{\boldsymbol{q}})$ becomes zero and the coherence length $\xi_B(\hat{\boldsymbol{q}},T=0)$ turns infinite. One then obtains the non-interacting spectrum
\begin{equation}\label{eq:BosonicNonInteractingSpectrumAllTemperatures}
	\Omega_{\pm}=\pm\epsilon(q),
\end{equation}
which is, in principle, \textit{temperature-independent} and implies an \textit{anisotropic} quadratic spectrum, since for a fixed strength of effective short-range and long-range dipole-dipole interactions, one can vary the orientation of the dipole moments to generate such a spectrum along certain directions in momentum domain. On the other hand, when the strengths of the involved interactions are kept arbitrary, the orientation of the dipole moments can be tuned to satisfy the condition
\begin{equation}\label{eq:AssumptionBosonicLinearSpectrumZeroTemperature}
	(\hat{\boldsymbol{q}}\cdot\hat{\bf e})^2\gg\dfrac{1}{3}+\dfrac{1}{\mu_0d^2_m}\Bigg(\dfrac{q^2}{4mNn_0(T=0)}-g\Bigg).
\end{equation}
In that case, a crossover takes place from the Bogoliubov energy spectrum to the following anisotropic \textit{phonon-like} spectrum
\begin{flalign}\label{eq:BosonicLinearSpectrumZeroTemperature}
	\Omega^p_{\pm,T=0}\approx\pm q\sqrt{\dfrac{Nn_0(T=0)V(\hat{\boldsymbol{q}})}{m}}.
\end{flalign}
That is a distinct characteristic of the dipolar Bose gas which, in comparison to the usual case of a Bose gas with purely short-range interactions, allows for an enriched zero-temperature energy spectrum. We should, however, bear in mind that the conditions in Eqs.~\eqref{eq:AssumptionBosonicNonInteractingSpectrumAllTemperatures} and \eqref{eq:AssumptionBosonicLinearSpectrumZeroTemperature} are valid for positive-valued coupling constants $g$ and $\mu_0d^2_m$ in the large-$N$ limit i.e.~in the weakly interacting regime.
\subsection{Finite temperatures: $0\lessapprox T<T_c$}
For finite temperatures below the critical one, we consider the following regimes.
\subsubsection{Regime $q\lambda^\prime\ll1$}
The self-consistent equation \eqref{eq:GeneralizedBogoliubovSpectrumBelowTc} is solved for the following pair of complex-valued energies
\begin{flalign}\label{eq:BosonicDampedBogoliubovSpectrumTemperatureT<T_c}
	\dfrac{\Omega_{\pm,q\lambda^\prime\ll1}}{Nq}=\sqrt{\dfrac{n_0(T)V(\hat{\boldsymbol{q}})}{m}}\Bigg[-iY(\hat{\boldsymbol{q}},T)\pm\sqrt{1-Y^2(\hat{\boldsymbol{q}},T)}\Bigg].
\end{flalign}
The latter define an anisotropic phonon-like spectrum featuring the damping parameter
\begin{equation}\label{eq:DampingParameter}
	Y(\hat{\boldsymbol{q}},T)=\dfrac{\xi(T)}{2\xi_B(\hat{\boldsymbol{q}},T)}.
\end{equation}
In the zero-temperature limit, such a spectrum reproduces the one found in Eq.~\eqref{eq:BosonicLinearSpectrumZeroTemperature}, since the zero coherence length $\xi(T)$ also leads the damping parameter $Y(\hat{\boldsymbol{q}},T)$ to vanish. At finite temperatures, the damping parameter is always non-zero. However, since $Y(\hat{\boldsymbol{q}},T)$ $\sim$$\sqrt{(\hat{\boldsymbol{q}}\cdot\hat{\bf e})^2\mu^2_0d_m+\widetilde{g}}$, the effect of damping for fixed strengths of the involved interactions can be significantly reduced along certain directions in momentum domain by tuning the orientation of the dipole moments. That is, again, a unique feature of the dipolar Bose gas distinguishing the latter from the case with purely short-range interactions, where such a tunability is absent when the strength of interactions is fixed \cite{Pastukhov2016}.
\subsubsection{Regime $q\lambda^\prime\gg1$}
The obtained energy solutions from Eq.~\eqref{eq:GeneralizedBogoliubovSpectrumBelowTc} read
\begin{flalign}\label{eq:BosonicSpectrumTemperatureT<T_c}
	\Omega_{\pm,q\lambda^\prime\gg1,0\lessapprox T<T_c}=\pm\sqrt{\epsilon^2(q)+2N\epsilon(q)nV(\hat{\boldsymbol{q}})},
\end{flalign}
and they are qualitatively similar to the Bogoliubov spectrum at zero temperature albeit with renormalized particle density due to the finite temperature. The associated superfluid density is calculated from the formula \cite{FetterWalecka}
\begin{flalign}\label{eq:SuperfluidDensity}
    \rho^{ii}_s(\hat{\boldsymbol{e}})=mn-\rho^{ii}_n(\hat{\boldsymbol{e}}),
\end{flalign}
where the density of the normal part of the fluid is
\begin{figure}[tb]
    \centering
	\subfloat[]{\includegraphics[scale=0.7]{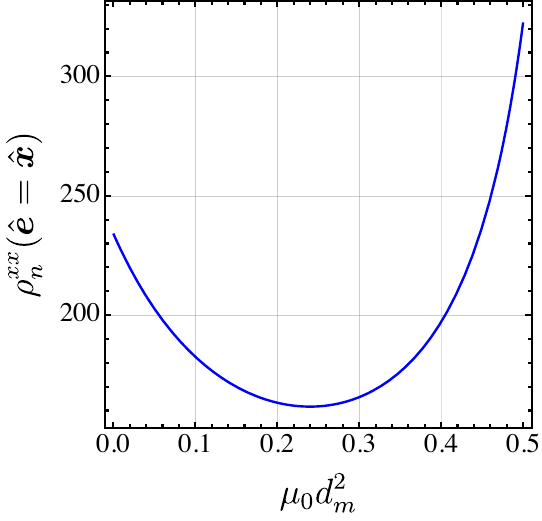}}\\
	\subfloat[]{\includegraphics[scale=0.7]{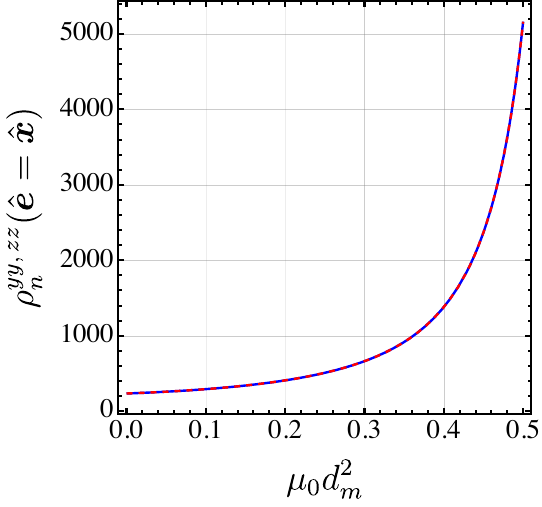}}
	\caption{The components of the normal-fluid density given in Eq.~\eqref{eq:NormalFluidDensity} (a) parallel and (b) perpendicular to the orientation of the dipole moments $(\hat{\boldsymbol{e}}=\hat{\boldsymbol{x}})$ as functions of the strength of dipole-dipole interactions $\mu^2_0d_m$ for fixed strength of short-range interactions $g=0.2$. In plot (b), component $\rho^{yy\,(zz)}_n(\hat{\boldsymbol{e}}=\hat{\boldsymbol{x}})$ is colored in red (blue). Beyond a certain value for the strength of dipole-dipole interactions (in the present numerical scenario, $\mu_0d^2_m\approx0.6$), the normal-fluid density becomes complex-valued.}
	\label{fig:NormalFluidDensity12}
\end{figure}
\begin{figure}[t]
    \centering
	\includegraphics[scale=0.7]{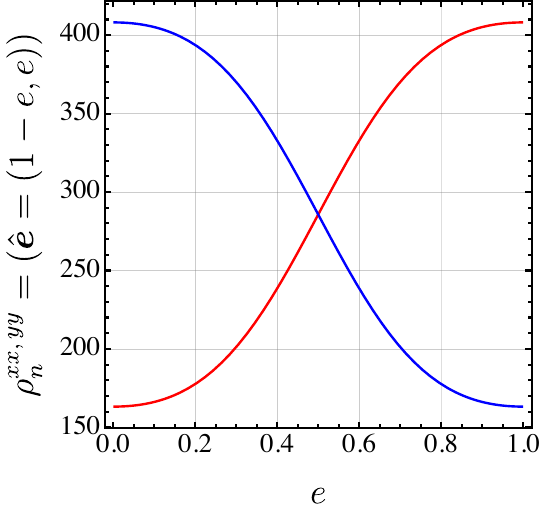}
	\caption{Evolution of the normal-fluid density components $\rho^{xx}_n(\hat{\boldsymbol{e}}=(1-e,e))$, in red-colored data, and $\rho^{yy}_n(\hat{\boldsymbol{e}}=(1-e,e))$, in blue-colored data, given in Eq.~\eqref{eq:NormalFluidDensity} as functions of the real-valued parameter $e\in[0.1]$ for fixed strengths of short-range and dipole-dipole interactions, $g=\mu^2_0d_m=0.2$.}
	\label{fig:NormalFluidDensity3}
\end{figure}
\begin{flalign}\label{eq:NormalFluidDensity}
    &\rho^{ii}_n(\hat{\boldsymbol{e}})=\dfrac{m^{3/2}T^4\pi}{30(Nn)^{5/2}}\int^{2\pi}_0d\phi\int^\pi_0d\theta\,\hat{q}^2_i\Big[g-\dfrac{\mu_0d^2_m}{3}\Big.\nonumber\\
    &+\mu_0d^2_m\dfrac{\left(e_z\cos\theta+\sin\theta(e_x\cos\phi+e_y\sin\phi)\right)^2}{e^2_x+e^2_y+e^2_z}\Big]^{-5/2}.
\end{flalign}
Index $i=\{x,y,z\}$ runs through the Cartesian coordinates and the symbol $\hat{q}_i$ stands for the $i$-th component of the unit vector in spherical coordinates. In the absence of dipole-dipole interactions, Eq.~\eqref{eq:NormalFluidDensity} reproduces the estimation for a Bose gas with purely short-range interactions \cite{Leggett2006}. In Fig.~\ref{fig:NormalFluidDensity12}, the density of the normal-fluid part is plotted against the strength of dipole-dipole interactions. The different scaling regarding the components parallel and perpendicular to the orientation of the dipole moments leads to a spatially anisotropic profile for the superfluid density $\rho^{ii}_s(\hat{\boldsymbol{e}})$. Most notably, the simultaneous presence of purely short-range and dipole-dipole interactions allows for the \textit{maximization} of the density for the superfluid component parallel to the orientation of the dipole moments. Such an outcome prompted us in Fig.~\ref{fig:NormalFluidDensity3} to illustrate the dependence of the normal-fluid density on varied orientation of the dipole moments; it is clear that the latter parameter controls the direction in real space along which the superfluid density exhibits the largest value.
\par
\begin{figure}[t]
    \centering
	\subfloat[]{\includegraphics[scale=0.7]{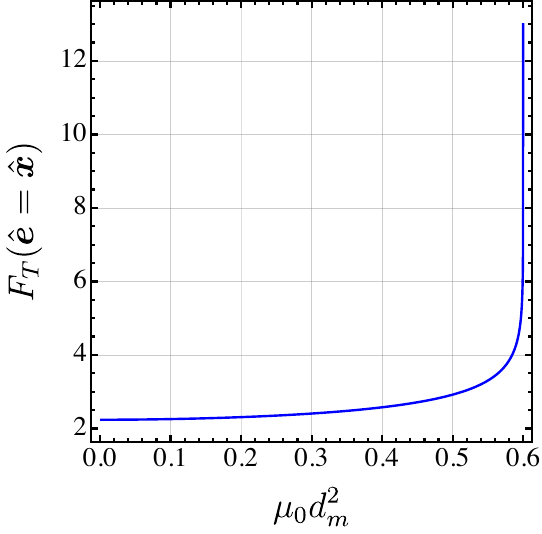}}
	\caption{The function given in Eq.~\eqref{eq:ThermalDepletionFunction} in terms of the strength of dipole-dipole interaction, $\mu^2_0d_m$, for orientation of the dipole moments along the $\hat{x}$ axis and for fixed strength of short-range interactions, $g=0.2$.}
	\label{fig:ThermalDepletion}
\end{figure}

 Considering also the estimation for the quantum depletion provided in Eq.~\eqref{eq:QuantumDepletion}, the \textit{total} depletion of the condensate at finite temperatures writes
\begin{flalign}
    n^{(Q)}_0+n^{(T)}_0,
\end{flalign}
where the contribution from the thermal depletion reads
\begin{flalign}\label{eq:ThermalDepletion}
    n^{(T)}_0=\dfrac{m^{3/2}T^2}{48n^{3/2}\pi^{5/2}}F_T(\hat{\boldsymbol{e}})
\end{flalign}
upon introducing the function
\begin{flalign}\label{eq:ThermalDepletionFunction}
    &F_T(\hat{\boldsymbol{e}})=\int^{2\pi}_0d\phi\int^{\pi}_0\sin\theta\,d\theta\Big[g-\dfrac{\mu_0d^2_m}{3}\Big.\nonumber\\
    &+\mu_0d^2_m\dfrac{\left(e_z\cos\theta+\sin\theta(e_x\cos\phi+e_y\sin\phi)\right)^2}{e^2_x+e^2_y+e^2_z}\Big]^{-1/2}.
\end{flalign}
As it is illustrated in Fig.~\ref{fig:ThermalDepletion}, the thermal depletion is a growing function of the strength of dipole-dipole interactions, for fixed short-range interactions, before it turns complex-valued beyond the numerical value $\mu_0d^2_m\approx0.6$.
\par Finally, we point out that when the condition
\begin{equation}\label{eq:AssumptionBosonicLinearSpectrumFiniteTemperatureQLambda>>1}
	(\hat{\boldsymbol{q}}\cdot\hat{\bf e})^2\gg\dfrac{1}{3}+\dfrac{1}{\mu_0d^2_m}\Bigg(\dfrac{q^2}{4mNn(T)}-g\Bigg)
\end{equation}
is satisfied, a crossover occurs from the Bogoliubov spectrum given by Eq.~\eqref{eq:BosonicSpectrumTemperatureT<T_c} to the following anisotropic phonon-like spectrum
\begin{flalign}\label{eq:BosonicLinearSpectrumTemperatureT<T_cQLambda>>1}
	\Omega^p_{\pm,q\lambda^\prime\gg1,0\lessapprox T<T_c}\approx\pm q\sqrt{\dfrac{Nn(T)V(\hat{\boldsymbol{q}})}{m}}.
\end{flalign}
Such a crossover is similar to the one described in the zero-temperature case (see Eqs.~\eqref{eq:AssumptionBosonicLinearSpectrumZeroTemperature}--\eqref{eq:BosonicLinearSpectrumZeroTemperature}), though in the present scenario, the temperature-dependent total particle density $n(T)$ is involved. At temperatures \textit{sufficiently close} to the zero temperature, where the condensate particle density can be considered equal to its zero-temperature value, one can estimate the \textit{crossover temperature} $T_\text{cross}(\hat{\boldsymbol{q}})$ for the transition from the Bogoliubov to the phonon-like spectrum to approximately be
\begin{flalign}\label{eq:CrossoverTemperature}
	16\pi^2T_\text{cross}(\hat{\boldsymbol{q}})\approx&\left(\dfrac{\pi^2}{mNV(\hat{\boldsymbol{q}})\Gamma(3/2)F(3/2;0)}\right)^{2/3}\times\nonumber\\
	&\Bigg(q^2-4mNn_0(T=0)V(\hat{\boldsymbol{q}})\Bigg)^{2/3}.
\end{flalign}
The function $F(3/2;0)$ is the Bose-Einstein integral function \cite{Robinson1951,AbramowitzStegun}. For the crossover temperature $T_\text{cross}(\boldsymbol{q})$ to be sensible, the term $V(\hat{\boldsymbol{q}})$ must be non-negative and the condition $q^2\leq4mn_0(T=0)(N-1)V(\hat{\boldsymbol{q}})$ must be met. The latter is the condition for the onset of an anisotropic phonon-like spectrum in the zero-temperature case, as observed in Eqs.~\eqref{eq:BosonicSpectrumZeroTemperature} and \eqref{eq:BosonicLinearSpectrumZeroTemperature}. We note that if the inequality 
\begin{equation}
	T_c<T_\text{cross}(\boldsymbol{q})
\end{equation}
is satisfied, the obtained spectrum
\begin{flalign}\label{eq:BosonicLinearSpectrumAllTemperaturesClosetoZeroTemperatureQLambda>>1}
	\Omega^p_{\pm,q\lambda^\prime\gg1,0\lessapprox T<T_\text{cross}(\boldsymbol{q})}\approx\pm q\sqrt{\dfrac{Nn_0(T=0)V(\hat{\boldsymbol{q}})}{m}}
\end{flalign}
is essentially \textit{temperature-independent} as long as the condensate particle density can be considered approximately equal to its zero-temperature value. Similar theoretical predictions have been made in the case of a quasi-two dimensional dipolar Bose gas with the strength of dipole-dipole interactions having been the tuning parameter \cite{Natu2013}. However, in the present scenario of a three-dimensional dipolar Bose gas, the temperature-independent spectrum is predicted to be engineered upon varying the orientation of the dipole moments.

\section{Conclusions}\label{sec:Conclusions}
In the present work, we investigated the interplay between purely short-range and dipole-dipole interactions in a spatially three-dimensional Bose gas. In Sec.~\ref{sec:ZeroTemperature}, we concluded that the coupling constant for the dipole-dipole interactions preserves the engineering scaling dimension to all orders of quantum corrections, thus the exact renormalization-group equation derived by Uzunov for the coupling constant of purely short-range interactions is valid throught the entire regime of interactions. Furthermore, in Sec.~\ref{sec:ShiftCriticalTemperature}, an exact estimation to order $\mathcal{O}(1/N^2)$ for the shift of the critical temperature was derived, where the contribution from dipole-dipole interactions is vanishing. We thus recovered the estimation for the shift of the critical temperature of a classical gas with purely short-range interactions. Finally in Sec.~\ref{sec:Spectrum}, we analytically identified conditions within the large-$N$ scheme for the orientation of the dipole moments giving rise to a temperature-independent non-interacting spectrum as well as to an anisotropic phonon-like spectrum at finite temperatures below the critical one. To conclude we note that any prediction made in the present work regarding the shift of the critical temperature and the obtained spectrum can be readily tested using existing experimental means \cite{Baranov2002}, while the revelation that purely short-range interactions are robust against the dipole-dipole interactions to all orders in perturbation theory at zero temperature may rekindle the interest in exploring novel features and concepts of quantum gases in the strongly interacting regime \cite{Adams2012}.

\acknowledgements
K.L.~is financially supported by the Deutsche Forschungsgemeinschaft (DFG) through the Walter Benjamin program (LA5962/2-1, Project id No.~567023139).


\appendix

\onecolumngrid 

\section{Vertex corrections at zero temperature}\label{sec:RenormalizationGroup}
Here we provide details regarding the derivation of Eqs.~\eqref{eq:OneLoopCorrectionFinal}--\eqref{eq:ThreeLoopCorrectionFinal} in the main text. Introducing the short-hand notation $n\equiv\{\boldsymbol{q}_n,i\Omega_n\}$ and $\psi^{(\dag)}_n\equiv\psi(\boldsymbol{q}_n,i\Omega_n)$, the vertex in Eq.~\eqref{eq:Vertex} comprising the effects of purely short-range and dipole-dipole interactions reads
\begin{flalign}\label{eq:VertexRewritten}
	&V=\sumint_{1,2,3,4}\chi(1-2)\,\delta_{1-2+3-4,0}\psi^\dag_1\psi_2\psi^\dag_3\psi_4,
\end{flalign}
where we have defined the expressions
\begin{flalign}\label{eq:Notations1}
	&\sumint_1:=\dfrac{1}{2\pi\beta}\sum_{i\Omega_1}\int d^dq_1,\qquad\chi(1-2):=\chi(\cos\theta_{\boldsymbol{q}_1-\boldsymbol{q}_2}),\qquad\delta_{1-2+3-4,0}:= 2\pi\beta\,\delta_{\boldsymbol{q}_1-\boldsymbol{q}_2+\boldsymbol{q}_3-\boldsymbol{q}_4,\boldsymbol{0}}\delta_{\Omega_1-\Omega_2+\Omega_3-\Omega_4,0}.
\end{flalign}
Under that short-hand notation, the bosonic Matsubara Green's function reads
\begin{equation}\label{eq:Notations2}
    G_1=\left[-i\Omega_1-\mu+\dfrac{q^2_1}{2m}\right]^{-1}.
\end{equation}
The action in Eq.~\eqref{eq:ActionForBosonicDipolarGasRewritten} is then represented as
\begin{flalign}\label{eq:ActionForBosonicDipolarGasFourierSpaceFinalForm}
	S=\sumint_1\psi^\dag_1G^{-1}_1\psi_1+V.
\end{flalign}
Considering the UV momentum cutoff $\Lambda$ as well as the dimensionless scaling parameter $1<\ell<\infty$, the split of the bosonic fields into low- and high-momentum modes writes
\begin{equation}
	\psi^{(\dag)}_1= \left\{
	\begin{array}{ll}
		\psi^{(\dag)}_{1,>}, & \dfrac{\Lambda}{\ell}\leq q_1\leq\Lambda,\\
		\psi^{(\dag)}_{1,<}, & 0\leq q_1\leq\dfrac{\Lambda}{\ell}.
	\end{array} 
	\right.
\end{equation}
The statistical averages over the high-momentum modes giving rise to vertex corrections take the form of the following infinite series
\begin{equation}\label{eq:PerturbationSeriesRewritten}
	-\dfrac{\langle V^2\rangle_>}{2!V_<}+\dfrac{\langle V^3\rangle_>}{3!V_<}-\dfrac{\langle V^4\rangle_>}{4!V_<}+\dots\,,
\end{equation}
where the low-momentum vertex $V_<$ is defined as
\begin{equation}
    V_<:=\sumint_{1,2,3,4}\delta_{1-2+3-4,0}\,\psi^\dag_{1,<}\psi_{2,<}\psi^\dag_{3,<}\psi_{4,<}.
\end{equation}
The contributing diagrams up to fourth order in the total coupling constant $\chi(1-2)$ are depicted in Fig.~\ref{fig:LadderDiagram}.
\subsection{One-loop vertex correction}
The statistical average $\langle V^2\rangle_>$, corresponding to the second diagram in Fig.~\ref{fig:LadderDiagram}, yields the following one-loop correction
\begin{flalign}
	&\dfrac{\langle V^2\rangle_>}{2!V_<}=2\sumint_1 \chi(-1) \chi(1)\,G_{1,>}G_{-1,>}=\dfrac{2}{\beta}\sum_{i\Omega_1}\int^\Lambda_{\Lambda/\ell}\dfrac{d^dq_1}{(2\pi)^3}\chi(\cos\theta_{\boldsymbol{q}_1})\chi(\cos\theta_{-\boldsymbol{q}_1})\,G(\boldsymbol{q}_1,i\Omega_1)G(-\boldsymbol{q}_1,-i\Omega_1),
\end{flalign}
where $G_{\pm1,>}$ is the bosonic Matsubara Green's function for the considered high-momentum modes. The summation over the bosonic Matsubara frequencies at zero temperature yields
\begin{equation}\label{eq:MatsubaraSummation}
	\dfrac{1}{\beta}\sum_{i\Omega_1}G(\boldsymbol{q}_1,i\Omega_1)G(-\boldsymbol{q}_1,-i\Omega_1)=\dfrac{\coth\left(\dfrac{\frac{q^2_1}{2m}-\mu}{2T}\right)}{2\left(\frac{q^2_1}{2m}-\mu\right)}\stackrel{T\to0}{\longrightarrow}\dfrac{m}{q^2_1}.
\end{equation}
The one-loop correction then reads
\begin{flalign}
	\dfrac{\langle V^2\rangle_>}{2!V_<}=\dfrac{2m}{(2\pi)^3}\int^\Lambda_{\Lambda/\ell}\dfrac{q^{d-1}_1dq_1}{q^2_1}\int^{2\pi}_0d\phi\int^{\pi}_0\sin d\theta_{\boldsymbol{q}_1}\,\theta_{\boldsymbol{q}_1}\,\chi(\cos\theta_{\boldsymbol{q}_1})\chi(\cos\theta_{-\boldsymbol{q}_1})=\dfrac{m}{2\pi^2}\Lambda^{d-2}\text{ln}\ell\int^{1}_{-1}dx_1\chi^2(x_1),
\end{flalign}
upon defining $x_1=\cos\theta_{\boldsymbol{q}_1}=\cos\theta_{-\boldsymbol{q}_1}$. The latter result is Eq.~\eqref{eq:OneLoopCorrectionFinal} in the main text.
\subsection{Two-loop vertex correction}
The third diagram in Fig.~\ref{fig:LadderDiagram} corresponds to the statistical average $\langle V^3\rangle_>$ giving rise to the two-loop correction
\begin{flalign}
	\dfrac{\langle V^3\rangle_>}{3!V_<}=&4\sumint_{1,2}\,\chi(-1)\chi(1-2)\chi(2)\,G_{1,>}G_{-1,>}\,G_{2,>}G_{-2,>}\nonumber\\
	=&\dfrac{4}{\beta^2}\sum_{i\Omega_1}\sum_{i\Omega_2}\int^\Lambda_{\Lambda/\ell}\dfrac{d^dq_1}{(2\pi)^3}\int^\Lambda_{\Lambda/\ell}\dfrac{d^dq_2}{(2\pi)^3}\chi(\cos\theta_{\boldsymbol{q}_1-\boldsymbol{q}_2})\prod^2_{L=1}G(\boldsymbol{q}_L,i\Omega_L)G(-\boldsymbol{q}_L,-i\Omega_L)\chi(\cos\theta_{\boldsymbol{q}_L}).
\end{flalign}
Similarly to Eq.~\eqref{eq:MatsubaraSummation}, we perform the summation over the bosonic Matsubara frequencies in the zero-temperature limit to find
\begin{flalign}
    \dfrac{\langle V^3\rangle_>}{3!V_<}=&\dfrac{4m^2}{(2\pi)^6}\left(\Lambda^{d-2}\text{ln}\ell\right)^2\int^{2\pi}_0d\phi_{\boldsymbol{q}_1}\int^{\pi}_0\sin\theta_{\boldsymbol{q}_1} d\theta_{\boldsymbol{q}_1}\int^{2\pi}_0d\phi_{\boldsymbol{q}_2}\int^{\pi}_0\sin\theta_{\boldsymbol{q}_2} d\theta_{\boldsymbol{q}_2}\left[g_0+g_d\left(3\cos^2\theta_{\boldsymbol{q}_1}-1\right)\right]\times\nonumber\\
    &\left[g_0+g_d\left(3\cos^2\theta_{\boldsymbol{q}_2}-1\right)\right]\left[g_0+g_d\left(3\cos^2\theta_{\boldsymbol{q}_1-\boldsymbol{q}_2}-1\right)\right].
\end{flalign}
Defining the vectors $\boldsymbol{q}_1=\Lambda(\cos\phi_{\boldsymbol{q}_1}\sin\theta_{\boldsymbol{q}_1},\sin\phi_{\boldsymbol{q}_1}\sin\theta_{\boldsymbol{q}_1},\cos\theta_{\boldsymbol{q}_1})$ and $\boldsymbol{q}_2=\Lambda(\cos\phi_{\boldsymbol{q}_2}\sin\theta_{\boldsymbol{q}_2},\sin\phi_{\boldsymbol{q}_2}\sin\theta_{\boldsymbol{q}_2},\cos\theta_{\boldsymbol{q}_2})$, we write
\begin{equation}
	\cos^2\theta_{\boldsymbol{q}_1-\boldsymbol{q}_2}=\dfrac{({\boldsymbol{q}_1}_z-{\boldsymbol{q}_2}_z)^2}{|{\boldsymbol{q}_1}-{\boldsymbol{q}_2}|^2}=\dfrac{(\cos\theta_{\boldsymbol{q}_1}-\cos\theta_{\boldsymbol{q}_2})^2}{2\left[1-\cos\theta_{\boldsymbol{q}_1}\cos\theta_{\boldsymbol{q}_2}-\sin\theta_{\boldsymbol{q}_1}\sin\theta_{\boldsymbol{q}_2}\cos(\phi_{\boldsymbol{q}_1}-\phi_{\boldsymbol{q}_2})\right]}.
\end{equation}
Upon making the transformation $\phi_{\boldsymbol{q}_2}=\phi_{\boldsymbol{q}_1}-\phi$, the two-loop correction reads
\begin{flalign}
	\dfrac{\langle V^3\rangle_>}{3!V_<}=&\dfrac{4m^2}{(2\pi)^6}\left(\Lambda^{d-2}\text{ln}\ell\right)^2\int^{2\pi}_0d\phi_{\boldsymbol{q}_1}\int^{\pi}_0\sin\theta_{\boldsymbol{q}_1}d\theta_{\boldsymbol{q}_1}\int^{2\pi}_0d\phi\int^{\pi}_0\sin\theta_{\boldsymbol{q}_2} d\theta_{\boldsymbol{q}_2}\left[g_0+g_d\left(3\cos^2\theta_{\boldsymbol{q}_1}-1\right)\right]\times\nonumber\\
    &\left[g_0+g_d\left(3\cos^2\theta_{\boldsymbol{q}_2}-1\right)\right]\left[g_0+g_d\left(3\dfrac{(\cos\theta_{\boldsymbol{q}_1}-\cos\theta_{\boldsymbol{q}_2})^2}{2(1-\cos\theta_{\boldsymbol{q}_1}\cos\theta_{\boldsymbol{q}_2}-\sin\theta_{\boldsymbol{q}_1}\sin\theta_{\boldsymbol{q}_2}\cos\phi)}-1\right)\right]\nonumber\\
    =&\dfrac{m^2}{(2\pi^2)^2}\left(\Lambda^{d-2}\text{ln}\ell\right)^2\int^{\pi}_0\sin\theta_{\boldsymbol{q}_1}d\theta_{\boldsymbol{q}_1}\int^{\pi}_0\sin\theta_{\boldsymbol{q}_2} d\theta_{\boldsymbol{q}_2}\left[g_0+g_d\left(3\cos^2\theta_{\boldsymbol{q}_1}-1\right)\right]\left[g_0+g_d\left(3\cos^2\theta_{\boldsymbol{q}_2}-1\right)\right]\times\nonumber\\
    &\left[g_0+g_d\left(\dfrac{3|\cos\theta_{\boldsymbol{q}_1}-\cos\theta_{\boldsymbol{q}_2}|}{2}-1\right)\right].
\end{flalign}
Subsequently, we define the variables $x_1=\cos\theta_{\boldsymbol{q}_1}$ and $x_2=\cos\theta_{\boldsymbol{q}_2}$ to cast the latter expression to the following form
\begin{flalign}
		\dfrac{\langle V^3\rangle_>}{3!V_<}&=\left(\dfrac{m}{2\pi^2}\Lambda^{d-2}\text{ln}\ell\right)^2\int^{1}_{-1}dx_1\int^{1}_{-1}dx_2\,\chi(x_1)\,\chi(x_2)\Bigg(g_0-g_d+g_d\dfrac{3|x_1-x_2|}{2}\Bigg),
\end{flalign}
which coincides with Eq.~\eqref{eq:TwoLoopCorrectionFinal} in the main text.
\subsection{Three-loop vertex correction}
The fourth diagram in Fig.~\ref{fig:LadderDiagram} gives rise to the following three-loop correction to the vertex $V_<$
\begin{flalign}
	\dfrac{\langle V^4\rangle_>}{4!V_<}
	=&8\sumint_{1,2,3}\chi(-1)\chi(1-2)\chi(2-3)\chi(3)\,G_{1,>}G_{-1,>}\,G_{2,>}G_{-2,>}G_{3,>}G_{-3,>}\nonumber\\
	=&\dfrac{8}{\beta^3}\sum_{i\Omega_1}\sum_{i\Omega_2}\sum_{i\Omega_3}\int^\Lambda_{\Lambda/\ell}\dfrac{d^dq_1}{(2\pi)^3}\int^\Lambda_{\Lambda/\ell}\dfrac{d^dq_2}{(2\pi)^3}\int^\Lambda_{\Lambda/\ell}\dfrac{d^dq_3}{(2\pi)^3}\chi(\cos\theta_{\boldsymbol{q}_1-\boldsymbol{q}_2})\chi(\cos\theta_{\boldsymbol{q}_2-\boldsymbol{q}_3})\prod^3_{L=1}G(\boldsymbol{q}_L,i\Omega_L)G(-\boldsymbol{q}_L,-i\Omega_L)\chi(\cos\theta_{\boldsymbol{q}_L})
\end{flalign}
Defining the vectors ${\boldsymbol{q}_1}=\Lambda(\cos\phi_{\boldsymbol{q}_1}\sin\theta_{\boldsymbol{q}_1},\sin\phi_{\boldsymbol{q}_1}\sin\theta_{\boldsymbol{q}_1},\cos\theta_{\boldsymbol{q}_1})$,  ${\boldsymbol{q}_2}=\Lambda(\cos\phi_{\boldsymbol{q}_2}\sin\theta_{\boldsymbol{q}_2},\sin\phi_{\boldsymbol{q}_2}\sin\theta_{\boldsymbol{q}_2},\cos\theta_{\boldsymbol{q}_2})$ and \newline ${\boldsymbol{q}_3}=\Lambda(\cos\phi_{\boldsymbol{q}_3}\sin\theta_{\boldsymbol{q}_3},\sin\phi_{\boldsymbol{q}_3}\sin\theta_{\boldsymbol{q}_3},\cos\theta_{\boldsymbol{q}_3})$, we write
\begin{flalign}
	\cos^2\theta_{\boldsymbol{q}_1-\boldsymbol{q}_2}=\dfrac{({\boldsymbol{q}_1}_z-{\boldsymbol{q}_2}_z)^2}{|{\boldsymbol{q}_1}-{\boldsymbol{q}_2}|^2}=\dfrac{(\cos\theta_{\boldsymbol{q}_1}-\cos\theta_{\boldsymbol{q}_2})^2}{2\left[1-\cos\theta_{\boldsymbol{q}_1}\cos\theta_{\boldsymbol{q}_2}-\sin\theta_{\boldsymbol{q}_1}\sin\theta_{\boldsymbol{q}_2}\cos(\phi_{\boldsymbol{q}_1}-\phi_{\boldsymbol{q}_2})\right]},\nonumber\\
	\cos^2\theta_{{\boldsymbol{q}_2}-{\boldsymbol{q}_3}}=\dfrac{({\boldsymbol{q}_2}_z-{\boldsymbol{q}_3}_z)^2}{|{\boldsymbol{q}_2}-{\boldsymbol{q}_3}|^2}=\dfrac{(\cos\theta_{\boldsymbol{q}_2}-\cos\theta_{\boldsymbol{q}_3})^2}{2\left[1-\cos\theta_{\boldsymbol{q}_2}\cos\theta_{\boldsymbol{q}_3}-\sin\theta_{\boldsymbol{q}_2}\sin\theta_{\boldsymbol{q}_3}\cos(\phi_{\boldsymbol{q}_2}-\phi_{\boldsymbol{q}_3})\right]}.
\end{flalign}	
Upon performing the summation over the bosonic Matsubara frequencies in the limit of zero temperature similarly to Eq.~\eqref{eq:MatsubaraSummation} and then making the transformations $\phi_{\boldsymbol{q}_1}=\phi_{\boldsymbol{q}_2}+\phi$ and $\phi_{\boldsymbol{q}_3}=\phi_{\boldsymbol{q}_2}-\widetilde{\phi}$, the three-loop correction reads
\begin{flalign}
	\dfrac{\langle V^4\rangle_>}{4!V_<}=&\dfrac{8m^3}{(2\pi)^9}\left(\Lambda^{d-2}\text{ln}\ell\right)^3\int^{2\pi}_0d\phi\int^{\pi}_0\sin\theta_{\boldsymbol{q}_1} d\theta_{\boldsymbol{q}_1}\int^{2\pi}_0d\phi_{\boldsymbol{q}_2}\int^{\pi}_0\sin\theta_{\boldsymbol{q}_2} d\theta_{\boldsymbol{q}_2}\int^{2\pi}_0d\widetilde{\phi}\int^{\pi}_0\sin\theta_{\boldsymbol{q}_3} d\theta_{\boldsymbol{q}_3}\times\nonumber\\
    &\left[g_0+g_d\left(3\cos^2\theta_{\boldsymbol{q}_1}-1\right)\right]\left[g_0+g_d\left(3\dfrac{(\cos\theta_{\boldsymbol{q}_1}-\cos\theta_{\boldsymbol{q}_2})^2}{2(1-\cos\theta_{\boldsymbol{q}_1}\cos\theta_{\boldsymbol{q}_2}-\sin\theta_{\boldsymbol{q}_1}\sin\theta_{\boldsymbol{q}_2}\cos\phi)}-1\right)\right]\times\nonumber\\
    &\left[g_0+g_d\left(3\dfrac{(\cos\theta_{\boldsymbol{q}_2}-\cos\theta_{\boldsymbol{q}_3})^2}{2(1-\cos\theta_{\boldsymbol{q}_2}\cos\theta_{\boldsymbol{q}_3}-\sin\theta_{\boldsymbol{q}_2}\sin\theta_{\boldsymbol{q}_3}\cos\widetilde{\phi})}-1\right)\right]\left[g_0+g_d\left(3\cos^2\theta_{\boldsymbol{q}_3}-1\right)\right].
\end{flalign}
We then integrate over the azimuthial angles $\phi$ and $\widetilde{\phi}$ to find
\begin{flalign}    
	\dfrac{\langle V^4\rangle_>}{4!V_<}=&\dfrac{m^3}{(2\pi^2)^3}\left(\Lambda^{d-2}\text{ln}\ell\right)^3\int^{\pi}_0\sin\theta_{\boldsymbol{q}_1} d\theta_{\boldsymbol{q}_1}\int^{\pi}_0\sin\theta_{\boldsymbol{q}_2} d\theta_{\boldsymbol{q}_2}\int^{\pi}_0\sin\theta_{\boldsymbol{q}_3} d\theta_{\boldsymbol{q}_3}\left[g_0+g_d\left(3\cos^2\theta_{\boldsymbol{q}_1}-1\right)\right]\times\nonumber\\
    &\left[g_0+g_d\left(3\dfrac{|\cos\theta_{\boldsymbol{q}_1}-\cos\theta_{\boldsymbol{q}_2}|}{2}-1\right)\right]\left[g_0+g_d\left(3\dfrac{|\cos\theta_{\boldsymbol{q}_2}-\cos\theta_{\boldsymbol{q}_3}|}{2}-1\right)\right]\left[g_0+g_d\left(3\cos^2\theta_{\boldsymbol{q}_3}-1\right)\right].
\end{flalign}
Defining the variables $x_1=\cos\theta_{\boldsymbol{q}_1}$, $x_2=\cos\theta_{\boldsymbol{q}_2}$ and $x_3=\cos\theta_{\boldsymbol{q}_3}$, the three-loop correction finally writes
\begin{flalign}
    \dfrac{\langle V^4\rangle_>}{4!V_<}=&\left(\dfrac{m}{2\pi^2}\Lambda^{d-2}\text{ln}\ell\right)^3\int^{1}_{-1}dx_1\int^{1}_{-1}dx_2\int^{1}_{-1}dx_3\,\chi(x_1)\chi(x_3)\Bigg(g_0-g_d+g_d\dfrac{3|x_1-x_2|}{2}\Bigg)\Bigg(g_0-g_d+g_d\dfrac{3|x_2-x_3|}{2}\Bigg)
\end{flalign}
reproducing Eq.~\eqref{eq:ThreeLoopCorrectionFinal} in the main text.
\section{Computation of the shift of the critical temperature}\label{sec:ComputationShiftCriticalTempeerature}
In this section we discuss the details regarding the estimation for the shift of the critical temperature given in Eq.~\eqref{eq:CriticalTemperatureShiftFinalResult} to order $\mathcal{O}(1/N^2)$. Starting with Eq.~\eqref{eq:CriticalTemperatureShiftExplicitForm}
\begin{flalign}
	\dfrac{\Delta T_c}{T^{(0)}_c}=\left.\dfrac{8\pi\lambda}{3\zeta(3/2)}\int\dfrac{d^3q}{(2\pi)^3}\dfrac{2m\left[\Sigma_{\widetilde{\psi}^\dag\widetilde{\psi}}(\boldsymbol{q},0)-\Sigma_{\widetilde{\psi}^\dag\widetilde{\psi}}(\boldsymbol{0},0)\right]}{q^2}\dfrac{1}{q^2+2m\left[\Sigma_{\widetilde{\psi}^\dag\widetilde{\psi}}(\boldsymbol{q},0)-\Sigma_{\widetilde{\psi}^\dag\widetilde{\psi}}(\boldsymbol{0},0)\right]}\right\vert_{|\psi_0|^2=0},
\end{flalign}
we enforce such a condition by considering terms in the integrand to linear order in the expression $\Sigma_{\widetilde{\psi}^\dag\widetilde{\psi}}(\boldsymbol{q},0)|_{|\psi_0|^2=0}-\Sigma_{\widetilde{\psi}^\dag\widetilde{\psi}}(\boldsymbol{0},0)|_{|\psi_0|^2=0}$. Therefore, we write
\begin{flalign}
    \dfrac{\Delta T_c}{T^{(0)}_c}
    \approx&\left.\dfrac{8\pi\lambda}{3\zeta(3/2)}\int\dfrac{d^dq}{(2\pi)^d}\int\dfrac{d^dk}{(2\pi)^d}\dfrac{2m\Gamma(\boldsymbol{k},0)}{q^4}\Big[G_{\widetilde{\psi}^\dag\widetilde{\psi}}(\boldsymbol{q},0)-G_{\widetilde{\psi}^\dag\widetilde{\psi}}(\boldsymbol{0},0)\Big]\right\vert_{|\psi_0|^2=0}.
\end{flalign}
Next, we substitute the involved full particle Matsubara Green's functions with the non-interacting one, given by Eq.~\eqref{eq:ParticlePropagatorIdealBosonicGas}, under the condition stated in Eq.~\eqref{eq:PatashinskiiCondition}:
\begin{flalign}
    \dfrac{\Delta T_c}{T^{(0)}_c}\approx&\dfrac{32m^2\pi\lambda}{3\zeta(3/2)}\int\dfrac{d^3q}{(2\pi)^3}\int\dfrac{d^3k}{(2\pi)^3}\dfrac{1}{q^4}\dfrac{\widetilde{g}+\mu_0d^2_m(\hat{\boldsymbol{k}}\cdot\hat{\boldsymbol{e}})^2}{1-N\left[\mu_0d^2_m(\hat{\boldsymbol{k}}\cdot\hat{\boldsymbol{e}})^2+\widetilde{g}\right]\Pi(\boldsymbol{k},0)}\Big[\dfrac{1}{(\boldsymbol{q}+\boldsymbol{k})^2}-\dfrac{1}{k^2}\Big].
\end{flalign}
Since the considered dipolar Bose gas is spatially isotropic and homogeneous, the outcome of the present calculation does \textit{not} depend on the orientation of the dipole moments. Therefore, to simplify the integration process, we choose to align the latter along the $z$ coordination axis, namely $\hat{\boldsymbol{e}}=\hat{\boldsymbol{z}}$. Thus, the expression for the shift of the critical temperature becomes
\begin{flalign}
    \dfrac{\Delta T_c}{T^{(0)}_c}\approx&\dfrac{32m^2\pi\lambda}{3\zeta(3/2)}\dfrac{1}{N}\int\dfrac{d^3q}{(2\pi)^3}\int\dfrac{d^3k}{(2\pi)^3}\dfrac{1}{q^4}\dfrac{u_0+u_g(3\cos^2\theta_k-1)}{1-N(u_0+u_g(3\cos^2\theta_k-1))\Pi(\boldsymbol{k},0)}\Big[\dfrac{1}{(\boldsymbol{q}+\boldsymbol{k})^2}-\dfrac{1}{k^2}\Big],
\end{flalign}
where we introduced the quantities $u_0=g$ and $3u_g=\mu_0d^2_m$. Following the prescription in Ref.~\cite{Baym2000}, we consider the integrations over momenta $\boldsymbol{q}$ and $\boldsymbol{k}$ in $d=4-\epsilon$ spatial dimensions, with $\epsilon$ being the regularization parameter $(0\leq\epsilon\leq1)$, in order to regularize the emerging ultraviolet divergencies. The former integration can thus be analytically evaluated to yield
\begin{equation}
    \int\dfrac{d^dq}{(2\pi)^d}\dfrac{1}{q^4}\Big[\dfrac{1}{(\boldsymbol{q}+\boldsymbol{k})^2}-\dfrac{1}{k^2}\Big]=\dfrac{\Gamma(d/2-1)\pi k^{d-6}}{(4\pi)^{d/2}\Gamma(d-3)\sin \pi d/2}.
\end{equation}
We note that the term $\Gamma(d-3)$ casting the result to vanish at $d=3$ is going to cancel by part of the subsequent integration over momentum $\boldsymbol{k}$. The bosonic polarization function is evaluated in the limit of small momenta $(k\to0)$ under the condition given in Eq.~\eqref{eq:PatashinskiiCondition} \cite{Abe1974}:
\begin{equation}
    \Pi(\boldsymbol{k},0)\approx-bk^{d-4},\qquad b=\dfrac{m^2T^{(N)}_c}{2}.
\end{equation}
Upon setting $y=\cos\theta_k$, we thus write the expression for the shift of the critical temperature as
\begin{flalign}\label{eq:CriticalTemperatureShiftIntermediateResult}
    \dfrac{\Delta T_c}{T^{(0)}_c}\approx&\dfrac{8\pi\lambda}{3\zeta(3/2)}\dfrac{1}{N}\dfrac{A_d}{(2\pi)^2}\int^\infty_0dk\int^1_{-1}dy\dfrac{u_0+u_g(3y^2-1)}{1+N(u_0+u_g(3y^2-1))bk^{d-4}}k^{2d-7},
\end{flalign}
where $A_d=\dfrac{\Gamma(d/2-1)\pi}{(4\pi)^{d/2}\Gamma(d-3)\sin(\pi d/2)}$. The integrand in Eq.~\eqref{eq:CriticalTemperatureShiftIntermediateResult} \textit{may} exhibit a pole depending on the relative values of the coupling constants $u_0$ and $u_g$. We further analyze such a scenario considering the integral 
\begin{flalign}\label{eq:Integral}
	I=A_d\int^\infty_0dk\int^1_{-1}dy\dfrac{u_0+u_g(3y^2-1)}{1+N(u_0+u_g(3y^2-1))bk^{d-4}}k^{2d-7}.
\end{flalign}
\begin{enumerate}
	\item When $u_g=0$, the integrand in Eq.~\eqref{eq:Integral} does not exhibit a pole. Upon setting $x=\dfrac{k^{4-d}}{bN u_0}$, we analytically evaluate the latter integral to find 
	\begin{flalign}
		&I_{u_g=0}=A_d\dfrac{b^{\alpha-1}N^\alpha}{\epsilon}\dfrac{\pi}{\sin(\pi\alpha)}2u^\alpha_0,\qquad\qquad\alpha=\dfrac{d-2}{4-d}.
	\end{flalign}
    To extract the result at the physically relevant limit $d\to3$ or $\epsilon\to1$, we expand the latter expression to lowest order in the term $(\epsilon-1)$:
    \begin{flalign}\label{eq:Integral_u0}
		&I_{u_g=0}|_{d\to3}\approx\dfrac{N}{8}u_0.
	\end{flalign}
    As implied above, the singularity of the function $\Gamma(d-3)$ in the limit $d\to3$ is counterbalanced by the vanishing term $\sin(\pi\alpha)$ in the corresponding limit $\alpha\to1$, thus yielding the finite result
    \begin{equation}\label{eq:FiniteLimit}
        \lim_{d\to3\,\text{or}\,\alpha\to1}\dfrac{1}{\Gamma(d-3)\sin(\pi\alpha)}=-\dfrac{1}{2\pi}.
    \end{equation}
	\item When $u_g\neq0$, the integrand in Eq.~\eqref{eq:Integral} can have a pole.
\begin{enumerate}
\item When $u_0+u_g(3y^2-1)>0$, the integrand of Eq.~\eqref{eq:Integral} does not exhibit a pole.
\begin{enumerate}
	\item When $u_g\geq u_0$, the integration variable y should satisfy either of the following conditions
	\begin{equation}
		y<-\sqrt{\dfrac{u_g-u_0}{3u_g}}\qquad\text{or}\qquad	y>\sqrt{\dfrac{u_g-u_0}{3u_g}}.
	\end{equation}
	Upon setting $x=\dfrac{k^{4-d}}{bN(u_0+u_g(3y^2-1)}$, Eq.~\eqref{eq:Integral} then becomes
	\begin{flalign}
		I^{+}_{u_g\geq u_0}&=A_d\dfrac{b^{\alpha-1}N^\alpha}{\epsilon}\Theta(u_g-u_0)\dfrac{\pi}{\sin(\pi\alpha)}\Bigg[\Theta\left(\sqrt{u_g-u_0}-\sqrt{3u_g}\right)\int^1_{-1}dy\left[u_0+u_g(3y^2-1)\right]^\alpha\Bigg.\\\nonumber&\Bigg.+2\Theta\left(\sqrt{3u_g}-\sqrt{u_g-u_0}\right)\int^1_{\sqrt{\frac{u_g-u_0}{3u_g}}}dy\left[u_0+u_g(3y^2-1)\right]^\alpha\Bigg].
	\end{flalign}
    Considering Eq.~\eqref{eq:FiniteLimit}, we analytically compute the remaining integral in the limit $\epsilon\to1$ to find
    \begin{flalign}\label{eq:Integral_ug>u0}
		I^{+}_{u_g\geq u_0}|_{d\to3}&=\dfrac{N}{8}\Theta(u_g-u_0)\Bigg[\Theta\left(\sqrt{u_g-u_0}-\sqrt{3u_g}\right)u_0\Bigg.\nonumber\\
        &\Bigg.+\Theta\left(\sqrt{3u_g}-\sqrt{u_g-u_0}\right)\dfrac{9u_0-2\sqrt{3}u_0\sqrt{\frac{u_g-u_0}{u_g}}+2\sqrt{3}u_g\sqrt{\frac{u_g-u_0}{u_g}}}{9}\Bigg].
	\end{flalign}
	\item When $u_g\leq u_0$, there is no applicable condition on the integration variable $y$. Eq.~\eqref{eq:Integral} then reads
    \begin{flalign}
		I^{+}_{u_g\leq u_0}&\approx A_d\dfrac{b^{\alpha-1}N^\alpha}{\epsilon}\Theta(u_0-u_g)\dfrac{\pi}{\sin(\pi\alpha)}\int^1_{-1}dy\left[u_0+u_g(3y^2-1)\right]^\alpha.
	\end{flalign}
    In the physically relevant limit $\epsilon\to1$ or $\alpha\to1$, the latter expression yields
    \begin{flalign}\label{eq:Integral_ug<u0}
		I^{+}_{u_g\leq u_0}|_{d\to3}&\approx\dfrac{N}{8}\Theta(u_0-u_g)u_0.
	\end{flalign}
\end{enumerate}			
	\item When $u_0+u_g(3y^2-1)<0$, the integrand in Eq.~\eqref{eq:Integral} has a pole. The following conditions for the integration variable $y$ and the coupling constants $u_0$ and $u_g$ are then in place
	\begin{equation}
			-\sqrt{\dfrac{u_g-u_0}{3u_g}}<y<\sqrt{\dfrac{u_g-u_0}{3u_g}}\qquad\text{and}\qquad u_g>u_0.
	\end{equation}
	Upon setting $x=-\dfrac{k^{4-d}}{bN(u_0+u_g(3y^2-1)}$, Eq.~\eqref{eq:Integral} becomes
	\begin{flalign}\label{eq:Integral-}
		I^{-}_{u_g\geq u_0}&=A_d\dfrac{b^{\alpha-1}N^\alpha}{\epsilon}\Theta(u_g-u_0)\pi\cot(\pi\alpha)\Bigg[\Theta\left(\sqrt{u_g-u_0}-\sqrt{3u_g}\right)\int^1_{-1}dy\left[-u_0-u_g(3y^2-1)\right]^\alpha\Bigg.\\\nonumber\Bigg.&+\Theta\left(\sqrt{3u_g}-\sqrt{u_g-u_0}\right)\int^{\sqrt{\frac{u_g-u_0}{3u_g}}}_{-\sqrt{\frac{u_g-u_0}{3u_g}}}dy\left[-u_0-u_g(3y^2-1)\right]^\alpha\Bigg].
	\end{flalign}
    As the physically relevant limit $d\to3$ or $\alpha\to1$ yields a finite outcome for the following ratio
    \begin{equation}\label{eq:FiniteLimit2}
        \lim_{d\to3\,\text{or}\,\alpha\to1}\dfrac{\cot(\pi\alpha)}{\Gamma(d-3)}=\lim_{d\to3\,\text{or}\,\alpha\to1}\dfrac{\cos(\pi\alpha)}{\Gamma(d-3)\sin(\pi\alpha)}=+\dfrac{1}{2\pi},
    \end{equation}
    Eq.~\eqref{eq:Integral-} correspondingly yields the result
    \begin{flalign}
		I^{-}_{u_g\geq u_0}|_{d\to3}\approx&\dfrac{N}{8}\Theta(u_g-u_0)\Bigg[\Theta\left(\sqrt{u_g-u_0}-\sqrt{3u_g}\right)u_0\nonumber\\
        +&\Theta\left(\sqrt{3u_g}-\sqrt{u_g-u_0}\right)\dfrac{2\sqrt{3}}{9}\sqrt{\frac{u_g-u_0}{u_g}}(u_0-u_g)\Bigg].
	\end{flalign}
\end{enumerate}
Since the computation for the critical temperature expression in Eq.~\eqref{eq:CriticalTemperatureShiftIntermediateResult} is performed within the large-$N$ limit (see Sec.~\ref{sec:LargeNAnalysis} in the main text), the involved coupling constants satisfy the conditions $u_0\to0$ and $u_g\to0$. Upon setting $u_0=0$ in the sum of expressions $I^+_{u_g\geq u_0}|_{d\to3}+I^-_{u_g\geq u_0}|_{d\to3}$, we find
\begin{equation}
    I_{u_0=0}|_{d\to3}=I^+_{u_g\geq u_0=0}|_{d\to3}+I^-_{u_g\geq u_0=0}|_{d\to3}=0.
\end{equation}
\end{enumerate}
Therefore, to lowest-order in the coupling constants $u_0$ and $u_g$, the integral in Eq.~\eqref{eq:Integral} at $d=3$ spatial dimensions reads
\begin{flalign}
	I|_{d\to3}=I_{u_g=0}|_{d\to3}+I_{u_0=0}|_{d\to3}=\dfrac{N}{8}u_0.
\end{flalign}
Hence, from Eq.~\eqref{eq:CriticalTemperatureShiftIntermediateResult}, the estimation for the shift of the critical temperature estimation yields
\begin{flalign}\label{eq:CriticalTemperatureShiftFinalResultAppendix}
    \dfrac{\Delta T_c}{T^{(0)}_c}\approx&\dfrac{32m^2\pi\lambda}{3\zeta(3/2)}\dfrac{I|_{d\to3}}{N(2\pi)^2}=\dfrac{m^2\lambda}{3\zeta(3/2)}\dfrac{g}{\pi},
\end{flalign}
upon reinstituting the original parametrization for the short-range coupling constant. Eq.~\eqref{eq:CriticalTemperatureShiftFinalResultAppendix} coincides with Eq.~\eqref{eq:CriticalTemperatureShiftFinalResult} in the main text.

\twocolumngrid

\renewcommand{\emph}{\textit}
\bibliography{BosonicDipolarGas}

\end{document}